\pdfoutput=1
\documentclass[runningheads]{llncs}

\usepackage[T1]{fontenc}
\usepackage[utf8]{inputenc}
\usepackage{lmodern}
\usepackage{amsmath,amssymb,amsfonts}
\usepackage{mathtools}
\usepackage{graphicx}
\usepackage{booktabs}
\usepackage{multirow}
\usepackage{array}
\usepackage{xcolor}
\usepackage[ruled,vlined,linesnumbered]{algorithm2e}
\usepackage[hypertexnames=false]{hyperref}
\usepackage{cleveref}
\usepackage{tikz}
\usetikzlibrary{arrows.meta,positioning,shapes.geometric,fit,backgrounds,calc}
\usepackage{enumitem}
\usepackage{placeins}
\usepackage{microtype}

\crefname{algocf}{Algorithm}{Algorithms}
\Crefname{algocf}{Algorithm}{Algorithms}
\SetAlFnt{\footnotesize}
\SetAlCapFnt{\footnotesize}
\SetAlCapNameFnt{\footnotesize}
\SetNlSty{textnormal}{}{}
\SetNlSkip{0.5em}

\hypersetup{
  colorlinks=true,
  linkcolor=blue!60!black,
  citecolor=green!45!black,
  urlcolor=blue!60!black
}

\newcommand{\R}{\mathbb{R}}

\newcommand{\calO}{\mathcal{O}}
\newcommand{\calA}{\mathcal{A}}
\newcommand{\calP}{\mathcal{P}}
\newcommand{\calG}{\mathcal{G}}
\newcommand{\calD}{\mathcal{D}}

\newcommand{\sfLN}{\mathsf{LN}}
\newcommand{\sfNorm}{\mathsf{Norm}}
\newcommand{\sfAttn}{\mathsf{Attn}}
\newcommand{\sfFFN}{\mathsf{FFN}}
\newcommand{\sfGELU}{\mathsf{GELU}}
\newcommand{\sfSoftmax}{\mathsf{Softmax}}

\newcommand{\sfOT}{\mathsf{OT1D}}
\newcommand{\deff}{d_{\mathrm{eff}}}
\newcommand{\dff}{d_{\mathrm{ff}}}
\newcommand{\dhdim}{d_h}
\newcommand{\onevec}{\mathbf{1}}
\newcommand{\perpone}{\mathbf{1}^\perp}
\newcommand{\norm}[1]{\left\|#1\right\|}
\newcommand{\fnorm}[1]{\left\|#1\right\|_F}
\newcommand{\relerr}{\mathrm{RelFrob}}
\newcommand{\ulp}{\mathrm{ulp}}

\begin{document}

\title{Full-Parameter Extraction of GPT-2-Style Transformers under Finite-Precision Discrete-Token Queries}
\titlerunning{Full-Parameter Extraction of GPT-2-Style Transformers}

\author{Yi Chen}
\authorrunning{Y. Chen}
\institute{Tsinghua University\\
\email{chenyi2023@tsinghua.edu.cn}}

\maketitle

\begin{abstract}
Cryptanalytic model extraction seeks \emph{functionally equivalent extraction}: recovering all internal weights of a black-box neural network up to unavoidable functional symmetries. Recent advances have extended extraction to multi-layer Transformers, yet existing full-parameter attacks assume either continuous post-embedding vector inputs or idealized \texttt{FP64} arithmetic. Whether an adversary restricted \emph{simultaneously} to discrete token-ID queries and native finite-precision (\texttt{FP32}, \texttt{TF32}, \texttt{FP16}, \texttt{BF16}) full-logits oracles can recover all identifiable parameters of a smooth-GELU, Pre-LN GPT-2-style Transformer remains open.

We first formalize this native finite-precision discrete-token threat model, reduce Pre-LN GPT-2-style symmetries to an exact $(d-1)$-dimensional canonical space, and prove that LayerNorm's $\varepsilon_{\mathrm{LN}}$ denominator induces an approximate global residual-scale symmetry whose estimation uncertainty sits near the \texttt{FP32} rounding floor. Because discrete inputs and smooth GELU preclude classical differential layer peeling while standard gradient fitting stalls in high-error local minima (due to readout gauge drift, lazy-kernel trapping, cross-layer head scrambling, GELU sign-flip traps, and finite-precision bias), we design a unified five-stage offline hybrid attack. It first exploits final LayerNorm's spherical geometry to algebraically recover and freeze the readout layer and hidden states up to a single orthogonal rotation, then breaks internal symmetries via overparameterized training with unbiased pruning, cross-layer head transport, and lossless closed-form sign-flip escape, before gauge-locked \texttt{FP64} polishing.

Under native \texttt{FP32} oracles, our attack recovers all canonical parameter blocks of a compact 6-layer GPT-2-style benchmark ($2.35\times 10^{-5}$ median and $4.14\times 10^{-4}$ worst-block error, $100\%$ head, neuron, and layer matching, $<10^{-5}$ unseen logits P95). At 12 layers, a multi-seed held-out suite recovers readout and exact layer ordering on all $8/8$ runs and reaches $48/48$ heads and $191/192$ neurons on one target, while an idealized \texttt{FP64} control isolates multi-seed stalling ($0/6$ full passes under 2 attempts) as a depth-driven non-convex optimization barrier rather than \texttt{FP32} rounding. Finally, across \texttt{TF32}, \texttt{FP16}, and \texttt{BF16}, we separate remediable solver failures from information-theoretic and numerical boundaries covering quantization collisions, softmax underflow, overflow, and module Jacobian conditioning.

\end{abstract}

\section{Introduction}
\label{sec:intro}

Modern language models based on the Transformer architecture~\cite{vaswani2017attention,radford2019language} are routinely deployed behind black-box prediction APIs that accept discrete token sequences $\mathbf{x} = (x_0,\dots,x_{T-1}) \in \{0,\dots,V-1\}^T$ and return next-token logits computed in a native single- or low-precision hardware format $\calP$ such as \texttt{FP32}, NVIDIA Ampere \texttt{TF32}, \texttt{FP16}, or \texttt{BF16}. Viewed through a cryptographic lens, the proprietary weights $\theta$ act as a secret key and the inference endpoint acts as an evaluation oracle $\calO^{\calP}_{\theta_{\calP}}$. The central cryptanalytic goal is exact key recovery---formalized in machine learning security as \emph{functionally equivalent extraction}~\cite{tramer2016stealing,jagielski2020high,carlini2020cryptanalytic}: given only black-box query access to $\calO^{\calP}_{\theta_{\calP}}$, can an adversary recover a parameterization $\widehat{\theta}$ that matches $\theta$ across every layer up to mathematically unavoidable functional symmetries, rather than merely distilling a behavioral surrogate whose internal weights and units bear no correspondence to the target?

Cryptanalytic weight recovery began with differential hyperplane and equation-solving attacks on piecewise-linear ReLU multilayer perceptrons (MLPs)~\cite{milli2019model,rolnick2020reverse,carlini2020cryptanalytic}, alongside complexity-theoretic hardness analyses for two-layer networks~\cite{chen2024hard}. Subsequent work achieved polynomial-time sign recovery for deep ReLU networks~\cite{canales2024polynomial}, extended polynomial-time extraction to hard-label oracles~\cite{chen2024hardlabel,carlini2025hardlabel}, addressed PReLU architectures~\cite{chen2025prelu}, and generalized differential cryptanalysis to smooth non-linear activations including GELU~\cite{asselineau2026nonlinear}---all under continuous \texttt{FP64} input queries. For autoregressive Transformers, attacks moved from low-rank SVD extraction of hidden dimensions and the final readout matrix $\mathbf{W}_U$ (up to $GL(d)$) on production APIs~\cite{carlini2024stealing,finlayson2024logits} to internal-layer extraction: Hasan and Vassilev~\cite{hasan2026curvature} used curvature structure and GELU parity to recover smooth Transformer FFNs under continuous precision; Lin et al.~\cite{lin2026multilayer} and Tang and Wang~\cite{tang2026gpt2} extracted full multi-layer Llama and GPT-2 weights via continuous post-embedding vectors in \texttt{FP64}; and Chen et al.~\cite{chen2026discrete} demonstrated discrete token-ID full-parameter extraction on multi-layer Llama-2 decoders in \texttt{FP64}. As summarized in \Cref{tab:related_comp}, a gap persists between these attacks and deployed endpoints: under \emph{simultaneous} discrete token-ID inputs and \emph{native finite-precision} (\texttt{FP32}, \texttt{TF32}, \texttt{FP16}, \texttt{BF16}) execution, continuous input probing is impossible, smooth GELU and Pre-LN remove ReLU critical-point geometry, and native hardware rounding injects both zero-mean noise and non-vanishing \emph{structured rounding bias} that interacts with parameter identifiability.

\emph{Why standard approaches fail and how our hybrid attack works.} Classical cryptanalytic peeling attacks require infinitesimal continuous perturbations to locate ReLU hyperplane boundaries, which is impossible with discrete token inputs and smooth GELU activations. Conversely, naive gradient-based fitting (model distillation) on discrete token--logits pairs stalls in high-error local minima with near-$0\%$ exact unit recovery: internal weights remain trapped near initialization (the \emph{lazy-NTK} regime~\cite{jacot2018neural,chizat2019lazy}) while the output layer drifts continuously along exact Transformer gauge symmetries~\cite{elhage2021mathematical,godfrey2022symmetries,wang2025gauge}. Our framework breaks this impasse by combining \emph{algebraic inversion} with \emph{symmetry-breaking structured optimization}. First, a Pre-LN Transformer's final LayerNorm confines every hidden state near a sphere of known radius $\sqrt{d}$ (up to $O(\varepsilon_{\mathrm{LN}})$) inside a $(d-1)$-dimensional zero-mean subspace; querying discrete tokens therefore traces an ellipsoid in logit space, letting us algebraically solve and \emph{freeze} the readout matrix $\mathbf{W}_U$ and all hidden targets up to a single orthogonal rotation before training any internal layer. Second, with the coordinate frame locked, we resolve three deep smooth-Transformer traps---overcomplete GELU slot contention, head scrambling across nearly commuting residual layers, and exact $\sfGELU(-z) = \sfGELU(z) - z$ sign-flip basins---via overparameterized training with unbiased pruning, cross-layer head transport, and closed-form least-squares sign-flip escape, followed by gauge-locked \texttt{FP64} polishing. Finally, drawing on IEEE~754 rounding analysis~\cite{higham2002accuracy,ieee754_2019}, mixed-precision arithmetic~\cite{micikevicius2018mixed,kalamkar2019study}, and Ampere \texttt{TF32} semantics~\cite{nvidia2020ampere}, we separate remediable solver failures from hard precision-induced limits. To our knowledge, ours is the first study to achieve functionally equivalent full-parameter extraction of multi-layer Pre-LN GPT-2-style Transformers under \emph{both} strictly discrete token-ID inputs \emph{and} native finite-precision hardware oracles, while establishing sub-\texttt{FP32} module-wise boundaries.

\begin{table}[t]
\centering
\caption{Positioning of our work relative to cryptanalytic model extraction literature across target architecture, input interface, online arithmetic precision, recovery scope, and finite-precision boundary analysis.}
\label{tab:related_comp}
\setlength{\tabcolsep}{2.5pt}
\renewcommand{\arraystretch}{1.15}
\scriptsize
\begin{tabular}{@{}
  >{\raggedright\arraybackslash}p{4.05cm}
  >{\raggedright\arraybackslash}p{1.65cm}
  >{\raggedright\arraybackslash}p{1.65cm}
  >{\raggedright\arraybackslash}p{1.65cm}
  >{\raggedright\arraybackslash}p{1.45cm}
  >{\centering\arraybackslash}p{0.85cm}@{}}
\toprule
Work & Target Arch. & Input Interface & Online Precision & Recovery Scope & Sub-\texttt{FP32} \\
\midrule
Carlini et al.\ (CRYPTO'20)~\cite{carlini2020cryptanalytic};\newline Canales-Mart\'inez et al.\ (EUROCRYPT'24)~\cite{canales2024polynomial} & Deep ReLU MLP & Continuous vector & \texttt{FP64} & Full (func.\ equiv.) & $\times$ \\
Chen et al.\ (ASIACRYPT'24)~\cite{chen2024hardlabel};\newline Carlini et al.\ (EUROCRYPT'25)~\cite{carlini2025hardlabel} & Deep ReLU MLP & Continuous (hard-label) & \texttt{FP64} & Full (func.\ equiv.) & $\times$ \\
Chen et al.\ (ASIACRYPT'25)~\cite{chen2025prelu};\newline Asselineau et al.\ (CRYPTO'26)~\cite{asselineau2026nonlinear} & PReLU / Smooth MLP & Continuous vector & \texttt{FP64} & Full (func.\ equiv.) & $\times$ \\
Carlini et al.\ (ICML'24)~\cite{carlini2024stealing};\newline Finlayson et al.\ (COLM'24)~\cite{finlayson2024logits} & Production LLM & Discrete token-ID & Production API & Final readout $\mathbf{W}_U$ only & $\times$ \\
Hasan \& Vassilev (arXiv'26)~\cite{hasan2026curvature} & Smooth Transf.\ FFN & Continuous vector & High precision & FFN weights only & $\times$ \\
Lin et al.\ (ePrint'26)~\cite{lin2026multilayer};\newline Tang \& Wang (arXiv'26)~\cite{tang2026gpt2} & Multi-layer Llama / GPT-2 & Continuous post-emb. & \texttt{FP64} & Full (func.\ equiv.) & $\times$ \\
Chen et al.\ (arXiv'26)~\cite{chen2026discrete} & Multi-layer Llama-2 & \textbf{Discrete token-ID} & \texttt{FP64} & Full (func.\ equiv.) & $\times$ \\
\midrule
\textbf{Ours} & \textbf{Multi-layer Pre-LN GPT-2-style} & \textbf{Discrete token-ID} & \textbf{Native FP32, TF32, FP16, BF16} & \textbf{Full (func.\ equiv.)} & \textbf{\checkmark} \\
\bottomrule
\end{tabular}
\end{table}

\subsubsection{Core Research Questions.}
\label{sec:rqs}
This paper studies functionally equivalent full-parameter extraction of multi-layer Pre-LN GPT-2-style causal Transformers---sharing token/positional embeddings, Pre-LN residual blocks, multi-head causal attention, smooth GELU FFNs, and final Pre-LN readout---under strictly discrete token-ID queries and native finite-precision full-logits oracles, addressing three questions:
\begin{enumerate}[label=\textbf{Q\arabic*.},leftmargin=2.2em]
    \item \emph{Native \texttt{FP32} full-parameter extraction:} Using only discrete token-ID queries and native \texttt{FP32} logits, can an adversary accurately recover all identifiable parameters across every layer up to unavoidable functional symmetries?
    \item \emph{Depth-scaling and low-precision degradation:} What structural optimization obstacles emerge as depth $L$ grows, and how does module-wise recoverability degrade across \texttt{FP32}, \texttt{TF32}, \texttt{FP16}, and \texttt{BF16}?
    \item \emph{Algorithmic failures vs.\ fundamental boundaries:} Which deep or low-precision extraction failures are remediable by solver redesign, and which reflect information-theoretic or numerical boundaries of finite-precision hardware?
\end{enumerate}

\subsubsection{Contributions.}
\label{sec:contrib}
This work makes four contributions:
\begin{itemize}[leftmargin=1.5em]
    \item \textbf{Finite-Precision Identifiability and Native Oracle Modeling (\Cref{sec:prelim}).} We formalize the native finite-precision discrete-token threat model (including explicit Ampere \texttt{TF32} rounding semantics), specialize Pre-LN GPT-2-style Transformer symmetries into an exact $(d-1)$-dimensional Helmert-basis canonical reduction, and prove (\Cref{thm:scale}) that global residual-stream scaling forms an approximate symmetry whose estimation uncertainty sits near the \texttt{FP32} rounding floor while scale-aligned canonical parameters remain identifiable.
    \item \textbf{Technical Obstacles, Algebraic Readout Identifiability, and Five-Stage Framework (\Cref{sec:insights,sec:method}).} We analyze five geometric and optimization obstacles behind the failure of naive gradient fitting in deep smooth discrete Transformers, prove exact algebraic identifiability of Stage-1 ellipsoid readout recovery up to $O(\deff)$ (\Cref{prop:stage1_readout}), and present a unified five-stage offline framework with explicit query and computational complexity bounds (\Cref{sec:complexity}) applicable across the Pre-LN GPT-2-style architectural family.
    \item \textbf{Multi-Layer Native \texttt{FP32} Extraction and Depth-Scaling Analysis (\Cref{sec:exp}).} On compact multi-layer GPT-2-style benchmarks under native \texttt{FP32} oracles, our framework recovers all canonical parameter blocks at 6 layers to $10^{-5}\text{--}10^{-4}$ relative error with $100\%$ head, neuron, and layer assignment. At 12 layers, a multi-seed held-out evaluation recovers readout and exact layer ordering across all runs, achieves near-complete structural recovery on one held-out target, and uses an idealized \texttt{FP64} control to isolate non-convex mid-layer optimization and low-curvature near-symmetric GELU neurons---rather than \texttt{FP32} rounding---as the residual depth-scaling bottleneck (with width, overcompleteness, and trained-weight scaling barriers analyzed in \Cref{sec:conclusion}).
    \item \textbf{Sub-\texttt{FP32} Module Boundaries and Theoretical Lower Bounds (\Cref{sec:exp,sec:boundaries}).} Across \texttt{TF32}, \texttt{FP16}, and \texttt{BF16}, we map empirical module-wise recoverability, show that solver redesign raises \texttt{FP16} unit coverage from $0\%$ to $100\%$, separate finite-sample variance reduction from irreducible structured rounding bias, and establish four information-theoretic and numerical boundaries covering quantization-cell collisions, softmax underflow, dynamic-range overflow, and module Jacobian conditioning.
\end{itemize}

\section{Preliminaries, Threat Model, and Canonical Identifiability}
\label{sec:prelim}

\paragraph{Notation.}
Throughout this paper, scalars (including dimensions $V$, $T_{\max}$, $d$, $\deff$, $H$, $\dhdim$, $L$, $\dff$ and sample counts $N$, $M$) are italic ($s$, $\lambda$, $\kappa$, $v$), vectors are bold lowercase ($\mathbf{x}$, $\mathbf{v}$, $\mathbf{b}_U$, $\mathbf{u}_f$, $\boldsymbol{\gamma}$, $\boldsymbol{\beta}$, $\onevec_d$), and matrices (including stacked sequence tensors over $T$ or $M$ rows) are bold uppercase ($\mathbf{W}_E$, $\mathbf{W}_U$, $\mathbf{Z}$, $\mathbf{H}^{(\ell)}$, $\mathbf{U}_f$, $\mathbf{M}_{QK}$, $\mathbf{R}$, $\mathbf{L}$). Parameter tuples are denoted $\theta$ (canonical $\theta_{\mathrm{can}}$, effective $\theta_{\mathrm{eff}}$), and sets or groups in calligraphic or blackboard bold ($\mathcal{V}$, $\calD$, $\calG_{\mathrm{exact}}$, $\R$).

\subsection{General Pre-LN GPT-2-Style Architecture}
\label{sec:arch}

We consider an $L$-layer Pre-LN GPT-2-style causal Transformer~\cite{vaswani2017attention,radford2019language,xiong2020layer} defined by public architectural hyperparameters $\mathsf{arch} = (V, T_{\max}, d, H, L, \dff, \varepsilon_{\mathrm{LN}})$, where $V$ is the vocabulary size, $T_{\max}$ is the maximum sequence length, $d$ is the residual-stream width, $H$ is the number of attention heads per layer with head dimension $\dhdim = d / H$, $\dff$ is the feed-forward width, $\varepsilon_{\mathrm{LN}} > 0$ is the LayerNorm variance stabilizer~\cite{ba2016layer}, and $\deff = d - 1$ denotes the centered residual dimension. We study smooth exact $\sfGELU(z) = \frac{1}{2}z\bigl(1 + \operatorname{erf}(z/\sqrt{2})\bigr)$~\cite{hendrycks2016gaussian} and untied readout weights $(\mathbf{W}_U, \mathbf{b}_U)$ with $V \gg d$; the untied setting is strictly more general for cryptanalysis than tied embeddings ($\mathbf{W}_U = \mathbf{W}_E^\top$), where readout recovery would directly expose $\mathbf{W}_E$. Benchmark dimensions (including the choice of $\dff$ and our overcompleteness ablation) are specified in \Cref{sec:exp_setup}.

Given a discrete token sequence $\mathbf{x} = (x_0,\dots,x_{T-1}) \in \mathcal{V}^T$ ($\mathcal{V} = \{0,\dots,V-1\}$, $1 \le T \le T_{\max}$), the initial residual state $\mathbf{H}^{(0)} \in \R^{T \times d}$ has row $t$ given by $\mathbf{h}_t^{(0)} = \mathbf{W}_E[x_t] + \mathbf{W}_P[t]$ for token embedding matrix $\mathbf{W}_E \in \R^{V\times d}$ and positional embedding matrix $\mathbf{W}_P \in \R^{T_{\max}\times d}$. Each layer $\ell \in \{0,\dots,L-1\}$ computes:
\begin{align}
\mathbf{U}_1^{(\ell)} &= \sfLN\bigl(\mathbf{H}^{(\ell)};\,\boldsymbol{\gamma}_1^{(\ell)}, \boldsymbol{\beta}_1^{(\ell)}\bigr), \label{eq:preln1}\\
\mathbf{M}^{(\ell)} &= \mathbf{H}^{(\ell)} + \sum_{a=0}^{H-1} \sfSoftmax\!\left(\frac{\mathbf{Q}_a^{(\ell)} (\mathbf{K}_a^{(\ell)})^\top}{\sqrt{\dhdim}} + \mathbf{M}_{\mathrm{causal}}\right) \mathbf{V}_a^{(\ell)} \mathbf{W}_{O,a}^{(\ell)} \nonumber\\
&\quad + \onevec_T (\mathbf{b}_O^{(\ell)})^\top, \label{eq:mha}\\
\mathbf{U}_2^{(\ell)} &= \sfLN\bigl(\mathbf{M}^{(\ell)};\,\boldsymbol{\gamma}_2^{(\ell)}, \boldsymbol{\beta}_2^{(\ell)}\bigr), \label{eq:preln2}\\
\mathbf{H}^{(\ell+1)} &= \mathbf{M}^{(\ell)} + \sfGELU\bigl(\mathbf{U}_2^{(\ell)} \mathbf{W}_{\mathrm{in}}^{(\ell)} + \onevec_T (\mathbf{b}_{\mathrm{in}}^{(\ell)})^\top\bigr)\, \mathbf{W}_{\mathrm{out}}^{(\ell)} + \onevec_T (\mathbf{b}_{\mathrm{out}}^{(\ell)})^\top, \label{eq:ffn}
\end{align}
where $\mathbf{Q}_a^{(\ell)} = \mathbf{U}_1^{(\ell)} \mathbf{W}_{Q,a}^{(\ell)} + \onevec_T (\mathbf{b}_{Q,a}^{(\ell)})^\top$ (analogously for $\mathbf{K}_a^{(\ell)}, \mathbf{V}_a^{(\ell)}$), $\mathbf{M}_{\mathrm{causal}}[t,s] = 0$ if $s \le t$ and $-\infty$ if $s > t$, and for any row vector $\mathbf{v}\in\R^d$,
\begin{equation}
\sfLN(\mathbf{v};\boldsymbol{\gamma},\boldsymbol{\beta}) = \boldsymbol{\gamma} \odot \frac{\mathbf{v} - \bar{v}\onevec_d}{\sqrt{\frac{1}{d}\norm{\mathbf{v} - \bar{v}\onevec_d}_2^2 + \varepsilon_{\mathrm{LN}}}} + \boldsymbol{\beta}, \qquad \bar{v} = \frac{1}{d}\sum_{i=1}^d v_i.
\label{eq:ln_def}
\end{equation}
After block $L-1$, final LayerNorm and untied linear readout yield logits $\mathbf{Z} \in \R^{T \times V}$:
\begin{equation}
\mathbf{U}_f = \sfLN\bigl(\mathbf{H}^{(L)};\,\boldsymbol{\gamma}_f,\boldsymbol{\beta}_f\bigr), \qquad \mathbf{Z} = \mathbf{U}_f \mathbf{W}_U + \onevec_T \mathbf{b}_U^\top.
\label{eq:readout}
\end{equation}

\subsection{Threat Model and Functionally Equivalent Extraction Objective}
\label{sec:threat}

\paragraph{Adversary Knowledge and Black-Box Restrictions.}
Let $\theta$ be the secret target parameters in \texttt{FP64}, cast strictly to an online serving precision $\calP$ chosen from \texttt{FP64}, \texttt{FP32}, \texttt{TF32}, \texttt{FP16}, or \texttt{BF16} via $\theta_{\calP} = \mathsf{Cast}_{\calP}(\theta)$. The adversary $\calA$ knows the public architectural specification $\mathsf{arch}$ and precision format $\calP$, but has zero access to $\theta$, $\theta_{\calP}$, continuous embeddings, intermediate hidden activations, attention weights, or gradients. All offline computation (permitted in \texttt{FP64}), including hyperparameter gating, model selection, and internal restarts, relies strictly on the queried dataset $\calD$ and an internal validation subset carved from $\calD$.

\paragraph{Native Finite-Precision Discrete-Token Oracle.}
The target endpoint exposes a deterministic evaluation oracle
\begin{equation}
\calO^{\calP}_{\theta_{\calP}} : \mathcal{V}^T \longrightarrow \calP^{T \times V}, \qquad \mathbf{x} \longmapsto \mathbf{Z}_{\mathbf{x}} = f_{\theta_{\calP}}^{\calP}(\mathbf{x}),
\label{eq:oracle_def}
\end{equation}
where every weight tensor, embedding lookup, matrix multiplication, LayerNorm, softmax, GELU, and output logit is executed strictly in native precision $\calP$. Because cuBLAS heuristics silently fall back to \texttt{FP32} on some small matrix shapes even with \texttt{allow\_tf32} enabled (verified in \Cref{sec:audit}), our \texttt{TF32} oracle unconditionally applies NVIDIA Ampere 10-bit round-to-nearest-ties-away truncation (\texttt{cvt.rna.tf32.f32})~\cite{nvidia2020ampere},
\begin{equation}
\mathsf{RNA}_{\mathrm{TF32}}(x_{\mathrm{int32}}) = (x_{\mathrm{int32}} + \texttt{0x1000}) \mathbin{\&} (\sim\texttt{0x1FFF}),
\label{eq:tf32_rna}
\end{equation}
to both operands of every matrix multiplication (using 32-bit IEEE-754 integer bit patterns). Due to causal masking, querying a length-$T_{\max}$ sequence for all $T_{\max}$ causal logit rows $\mathbf{Z}_{\mathbf{x}} \in \calP^{T_{\max}\times V}$ is information-theoretically identical to querying all $T_{\max}$ causal prefixes $(x_0),\dots,(x_0,\dots,x_{T_{\max}-1})$; we report both unique sequence counts $N$ and unique causal logit positions $N\cdot T_{\max}$.

\paragraph{Functionally Equivalent Extraction Objective.}
Given $\calD = \{(\mathbf{x}_n, \mathbf{Z}_{\mathbf{x}_n})\}_{n=1}^N$, the adversary outputs a canonical model $\widehat{\theta}_{\mathrm{can}}$. Extraction succeeds as \emph{functionally equivalent extraction}~\cite{jagielski2020high} at tolerances $(\tau_{\mathrm{worst}}, \tau_{\mathrm{med}}, \tau_{\mathrm{func}})$ if, after quotienting out the exact gauge group $\calG_{\mathrm{exact}}$ and global residual scale $s$ (\Cref{sec:identifiability}):
\begin{enumerate}[leftmargin=1.5em,itemsep=1pt]
    \item \emph{Parameter-space accuracy:} Every canonical parameter block $b$ satisfies the worst-block bound $\max_b \relerr(\widehat{\theta}_b, \theta_b) \le \tau_{\mathrm{worst}}$ (complemented by median block error $\le \tau_{\mathrm{med}}$), with $100\%$ head coverage, $100\%$ neuron coverage (at unit tolerance $10^{-2}$), and $100\%$ layer-assignment accuracy;
    \item \emph{Functional fidelity:} On strictly unseen evaluation splits (\texttt{standard}, \texttt{short}, \texttt{long}, and \texttt{small\_gap}), relative logits error satisfies $\mathrm{P95} \le \tau_{\mathrm{func}}$ and $\max \le 10\tau_{\mathrm{func}}$.
\end{enumerate}
For sub-\texttt{FP32} precisions, we evaluate parameter error against \emph{both} the online quantized weights $\theta_{\calP}$ and the pre-quantization \texttt{FP64} weights $\theta$ to distinguish algorithmic error from irreducible quantization-cell loss (\Cref{sec:boundaries}).

\subsection{Canonical Reduction and Gauge Symmetries}
\label{sec:identifiability}

Transformer weights admit functional symmetries documented across circuit analysis, gauge theory, and recent extraction studies~\cite{elhage2021mathematical,godfrey2022symmetries,wang2025gauge,tang2026gpt2,chen2026discrete}. To establish a canonical space for both optimization and post-hoc evaluation, we specialize these symmetries to Pre-LN GPT-2-style Transformers using an explicit orthonormal Helmert basis on the centered subspace $\perpone$, and then analyze the finite-precision global scale symmetry.

\begin{lemma}[Exact $(d-1)$-Dimensional Canonical Reduction]
\label{lem:canonical}
Let $\mathbf{U}_0 \in \R^{d \times \deff}$ ($\deff = d-1$) be the deterministic orthonormal Helmert basis of $\perpone = \{\mathbf{v}\in\R^d : \onevec_d^\top \mathbf{v} = 0\}$, with columns $k=1,\dots,d-1$ given by
\begin{equation}
\begin{aligned}
(\mathbf{U}_0)_{i,k} &= \frac{1}{\sqrt{k(k+1)}}\;\;(i \le k), \qquad
(\mathbf{U}_0)_{k+1,k} = \frac{-k}{\sqrt{k(k+1)}}, \\
(\mathbf{U}_0)_{i,k} &= 0\;\;(i > k+1).
\end{aligned}
\label{eq:helmert}
\end{equation}
Every $L$-layer Pre-LN GPT-2-style model $f_\theta$ is functionally identical over $\R$ to an absorbed canonical model $f_{\theta_{\mathrm{can}}}$ operating strictly in $\R^{\deff}$ with $\sfNorm_{\deff}(\tilde{\mathbf{h}}) = \tilde{\mathbf{h}} / \sqrt{\norm{\tilde{\mathbf{h}}}_2^2 / d + \varepsilon_{\mathrm{LN}}}$, zero-mean embeddings $\frac{1}{V}\sum_v\tilde{\mathbf{W}}_E[v] = \mathbf{0}$ (with mean $\boldsymbol{\mu}_E^\top = \tfrac{1}{V}\onevec_V^\top (\mathbf{W}_E \mathbf{U}_0)$), absorbed LayerNorm $(\boldsymbol{\gamma},\boldsymbol{\beta})$, and $\tilde{\mathbf{b}}_K = \tilde{\mathbf{b}}_V = \mathbf{0}$, via:
\begin{align}
\tilde{\mathbf{W}}_E &= \mathbf{W}_E \mathbf{U}_0 - \onevec_V \boldsymbol{\mu}_E^\top, \qquad \tilde{\mathbf{W}}_P = \mathbf{W}_P \mathbf{U}_0 + \onevec_{T_{\max}} \boldsymbol{\mu}_E^\top, \\
\tilde{\mathbf{W}}_U &= \mathbf{U}_0^\top \operatorname{diag}(\boldsymbol{\gamma}_f) \mathbf{W}_U, \qquad \tilde{\mathbf{b}}_U = \mathbf{b}_U + \mathbf{W}_U^\top \boldsymbol{\beta}_f, \\
\tilde{\mathbf{W}}_\star^{(\ell)} &= \mathbf{U}_0^\top \operatorname{diag}(\boldsymbol{\gamma}_1^{(\ell)}) \mathbf{W}_\star^{(\ell)}\; (\star\in\{Q,K,V\}), \quad \tilde{\mathbf{b}}_Q^{(\ell)} = \mathbf{b}_Q^{(\ell)} + (\mathbf{W}_Q^{(\ell)})^\top \boldsymbol{\beta}_1^{(\ell)}, \\
\tilde{\mathbf{W}}_O^{(\ell)} &= \mathbf{W}_O^{(\ell)} \mathbf{U}_0, \quad \tilde{\mathbf{b}}_O^{(\ell)} = \mathbf{U}_0^\top \mathbf{b}_O^{(\ell)} + (\mathbf{W}_O^{(\ell)} \mathbf{U}_0)^\top \bigl(\mathbf{b}_V^{(\ell)} + (\mathbf{W}_V^{(\ell)})^\top \boldsymbol{\beta}_1^{(\ell)}\bigr), \\
\tilde{\mathbf{W}}_{\mathrm{in}}^{(\ell)} &= \mathbf{U}_0^\top \operatorname{diag}(\boldsymbol{\gamma}_2^{(\ell)}) \mathbf{W}_{\mathrm{in}}^{(\ell)}, \qquad \tilde{\mathbf{b}}_{\mathrm{in}}^{(\ell)} = \mathbf{b}_{\mathrm{in}}^{(\ell)} + (\mathbf{W}_{\mathrm{in}}^{(\ell)})^\top \boldsymbol{\beta}_2^{(\ell)}, \\
\tilde{\mathbf{W}}_{\mathrm{out}}^{(\ell)} &= \mathbf{W}_{\mathrm{out}}^{(\ell)} \mathbf{U}_0, \qquad \tilde{\mathbf{b}}_{\mathrm{out}}^{(\ell)} = \mathbf{U}_0^\top \mathbf{b}_{\mathrm{out}}^{(\ell)}.
\end{align}
\end{lemma}

\begin{proof}
Because $\mathbf{U}_0 \in \R^{d \times \deff}$ has orthonormal columns spanning $\perpone$, every Pre-LN centering step acts on any row vector $\mathbf{h} \in \R^d$ as $\mathbf{P}_{\perpone} \mathbf{h} = \mathbf{h} - \bar{h}\onevec_d = \mathbf{U}_0(\mathbf{U}_0^\top \mathbf{h})$, annihilating $\mathrm{span}(\onevec_d)$ while preserving Euclidean norms $\norm{\mathbf{P}_{\perpone} \mathbf{h}}_2 = \norm{\mathbf{U}_0^\top \mathbf{h}}_2$; hence the variance denominator retains the exact factor $1/d$, i.e., $\frac{1}{d}\norm{\mathbf{P}_{\perpone} \mathbf{h}}_2^2 + \varepsilon_{\mathrm{LN}} = \frac{1}{d}\norm{\tilde{\mathbf{h}}}_2^2 + \varepsilon_{\mathrm{LN}}$. Absorbing $\operatorname{diag}(\boldsymbol{\gamma})\cdot + \boldsymbol{\beta}$ into downstream affine maps is exact; the key bias term $\mathbf{q}_t^\top \mathbf{b}_{K,a}$ is constant across keys $s \le t$ and cancels under row-wise softmax; $\sum_{s\le t}\alpha_{t,s,a} \mathbf{b}_{V,a} = \mathbf{b}_{V,a}$ folds into $\tilde{\mathbf{b}}_O$; and shifting $(\mathbf{W}_E \mathbf{U}_0, \mathbf{W}_P \mathbf{U}_0)$ by $(-\onevec_V\boldsymbol{\mu}_E^\top,+\onevec_{T_{\max}}\boldsymbol{\mu}_E^\top)$ leaves $\mathbf{H}^{(0)} \mathbf{U}_0$ invariant while enforcing $\frac{1}{V}\sum_v \tilde{\mathbf{W}}_E[v] = \mathbf{0}$. \qed
\end{proof}

\begin{proposition}[Exact Gauge Quotient~\cite{elhage2021mathematical,godfrey2022symmetries,wang2025gauge}]
\label{prop:symmetries}
Define the effective parameter tuple
\[
\theta_{\mathrm{eff}} = \bigl(\tilde{\mathbf{W}}_E, \tilde{\mathbf{W}}_P, \tilde{\mathbf{W}}_U, \tilde{\mathbf{b}}_U, \{\mathbf{M}_{QK}^{(\ell)}, \mathbf{r}_K^{(\ell)}, \mathbf{M}_{OV}^{(\ell)}, \tilde{\mathbf{b}}_O^{(\ell)}, \tilde{\mathbf{W}}_{\mathrm{in}}^{(\ell)}, \tilde{\mathbf{b}}_{\mathrm{in}}^{(\ell)}, \tilde{\mathbf{W}}_{\mathrm{out}}^{(\ell)}, \tilde{\mathbf{b}}_{\mathrm{out}}^{(\ell)}\}_{\ell=0}^{L-1}\bigr),
\]
with $GL(\dhdim)$-invariant per-head bilinear tensors for $a \in \{0,\dots,H-1\}$:
\begin{equation}
\begin{aligned}
\mathbf{M}_{QK,a}^{(\ell)} &= \frac{1}{\sqrt{\dhdim}} \tilde{\mathbf{W}}_{Q,a}^{(\ell)} (\tilde{\mathbf{W}}_{K,a}^{(\ell)})^\top, \qquad
\mathbf{r}_{K,a}^{(\ell)} = \frac{1}{\sqrt{\dhdim}} \tilde{\mathbf{W}}_{K,a}^{(\ell)} \tilde{\mathbf{b}}_{Q,a}^{(\ell)}, \\
\mathbf{M}_{OV,a}^{(\ell)} &= \tilde{\mathbf{W}}_{V,a}^{(\ell)} \tilde{\mathbf{W}}_{O,a}^{(\ell)}.
\end{aligned}
\label{eq:head_invariants}
\end{equation}
Beyond \Cref{lem:canonical} and \eqref{eq:head_invariants}, the exact functional symmetry group $\calG_{\mathrm{exact}}$ on $\theta_{\mathrm{eff}}$ (with untied readout) is generated by: (i)~a \emph{single global orthogonal matrix} $\mathbf{R} \in O(\deff)$ acting jointly across all layers ($\tilde{\mathbf{W}}_E \mapsto \tilde{\mathbf{W}}_E \mathbf{R}^\top$, $\tilde{\mathbf{W}}_P \mapsto \tilde{\mathbf{W}}_P \mathbf{R}^\top$, $\tilde{\mathbf{W}}_U \mapsto \mathbf{R}\tilde{\mathbf{W}}_U$, $\mathbf{M}_{QK,a}\mapsto \mathbf{R} \mathbf{M}_{QK,a} \mathbf{R}^\top$, $\mathbf{r}_{K,a}\mapsto \mathbf{R} \mathbf{r}_{K,a}$, $\mathbf{M}_{OV,a}\mapsto \mathbf{R} \mathbf{M}_{OV,a} \mathbf{R}^\top$, $\tilde{\mathbf{b}}_O\mapsto \mathbf{R} \tilde{\mathbf{b}}_O$, $\tilde{\mathbf{W}}_{\mathrm{in}}\mapsto \mathbf{R} \tilde{\mathbf{W}}_{\mathrm{in}}$, $\tilde{\mathbf{W}}_{\mathrm{out}}\mapsto \tilde{\mathbf{W}}_{\mathrm{out}} \mathbf{R}^\top$, $\tilde{\mathbf{b}}_{\mathrm{out}}\mapsto \mathbf{R} \tilde{\mathbf{b}}_{\mathrm{out}}$); and (ii)~per-layer head and neuron permutations $(\pi_\ell, \sigma_\ell) \in S_H \times S_{\dff}$.
\end{proposition}

While $\calG_{\mathrm{exact}}$ governs exact real arithmetic, finite-precision inference introduces an \emph{approximate} symmetry that dominates raw parameter error unless handled explicitly.

\begin{theorem}[Approximate Global Residual-Stream Scale Symmetry and Finite-Precision Cram\'er--Rao Floor]
\label{thm:scale}
Jointly scaling all residual-stream writers by a single scalar $s > 0$---namely $(\tilde{\mathbf{W}}_E, \tilde{\mathbf{W}}_P, \mathbf{M}_{OV}^{(\ell)}, \tilde{\mathbf{b}}_O^{(\ell)}, \tilde{\mathbf{W}}_{\mathrm{out}}^{(\ell)}, \tilde{\mathbf{b}}_{\mathrm{out}}^{(\ell)}) \mapsto s\cdot(\cdots)$---scales every intermediate residual vector as $\tilde{\mathbf{h}} \mapsto s\tilde{\mathbf{h}}$ and satisfies
\begin{equation}
\begin{aligned}
\sfNorm_{\deff}(s\tilde{\mathbf{h}}) &= \frac{\tilde{\mathbf{h}}}{\sqrt{\norm{\tilde{\mathbf{h}}}_2^2/d + \varepsilon_{\mathrm{LN}}/s^2}} \\
&= \sfNorm_{\deff}(\tilde{\mathbf{h}})\!\left(1 + \frac{\gamma_h}{2}\!\left(1 - s^{-2}\right) + O\!\left(\gamma_h^2 (1 - s^{-2})^2\right)\right),
\end{aligned}
\label{eq:scale_sym}
\end{equation}
where $\sigma_h^2 = \norm{\tilde{\mathbf{h}}}_2^2/d$ and $\gamma_h = \frac{\varepsilon_{\mathrm{LN}}}{\sigma_h^2 + \varepsilon_{\mathrm{LN}}}$. At $\varepsilon_{\mathrm{LN}} = 0$, $s > 0$ is an exact symmetry; for $\varepsilon_{\mathrm{LN}} > 0$, its exact logarithmic sensitivity at $s=1$ is $\gamma_h$. Under a linearized additive i.i.d.\ Gaussian noise model $Z_i(s) = Z_i^{\mathrm{exact}}(s) + \eta_i$ with $\eta_i \sim \mathcal{N}(0, \sigma_{\mathrm{logits}}^2)$ over $N_{\mathrm{eff}}$ scalar logit observations, any locally unbiased estimator $\hat{s}$ around $s=1$ satisfies the Cram\'er--Rao lower bound
\begin{equation}
\operatorname{Std}(\hat{s} - 1) \;\ge\; \frac{\sigma_{\mathrm{logits}}}{c_{\mathrm{scale}}\,\gamma_h\sqrt{N_{\mathrm{eff}}}},
\label{eq:crb_scale}
\end{equation}
where $c_{\mathrm{scale}} = \sqrt{\frac{1}{N_{\mathrm{eff}}}\sum_{i=1}^{N_{\mathrm{eff}}} \bigl(\gamma_h^{-1}\partial Z_i^{\mathrm{exact}}/\partial\log s|_{s=1}\bigr)^2}$ is the RMS normalized logit sensitivity.
\end{theorem}

\begin{proof}
By induction over layers $\ell = 0,\dots,L-1$, scaling $(\tilde{\mathbf{W}}_E, \tilde{\mathbf{W}}_P)$ by $s$ gives $\tilde{\mathbf{H}}^{(0)} \mapsto s\tilde{\mathbf{H}}^{(0)}$; assuming $\tilde{\mathbf{h}}^{(\ell)} \mapsto s\tilde{\mathbf{h}}^{(\ell)}$ row-wise, the LayerNorm output satisfies
\[
\sfNorm_{\deff}(s\tilde{\mathbf{h}}) = \frac{s\tilde{\mathbf{h}}}{\sqrt{s^2\sigma_h^2 + \varepsilon_{\mathrm{LN}}}} = \frac{\tilde{\mathbf{h}}}{\sqrt{\sigma_h^2 + \varepsilon_{\mathrm{LN}}}} \cdot \Bigl(1 + \gamma_h(s^{-2} - 1)\Bigr)^{-1/2},
\]
and scaling the residual writers $(\mathbf{M}_{OV}^{(\ell)}, \tilde{\mathbf{b}}_O^{(\ell)}, \tilde{\mathbf{W}}_{\mathrm{out}}^{(\ell)}, \tilde{\mathbf{b}}_{\mathrm{out}}^{(\ell)})$ by $s$ maintains $\tilde{\mathbf{h}}^{(\ell+1)} \mapsto s\tilde{\mathbf{h}}^{(\ell+1)}$ up to the $O(\gamma_h)$ LayerNorm perturbation. Expanding $(1 + \delta)^{-1/2} = 1 - \frac{1}{2}\delta + O(\delta^2)$ at $\delta = \gamma_h(s^{-2}-1)$ yields \eqref{eq:scale_sym}. Differentiating with respect to $\log s$ (i.e., $s\frac{\partial}{\partial s}$) at $s=1$ gives $\bigl.\frac{\partial}{\partial\log s}\sfNorm_{\deff}(s\tilde{\mathbf{h}})\bigr|_{s=1} = \gamma_h\,\sfNorm_{\deff}(\tilde{\mathbf{h}})$. Under the additive i.i.d.\ Gaussian model $\eta_i \sim \mathcal{N}(0,\sigma_{\mathrm{logits}}^2)$, the scalar Fisher information at $s=1$ is
\[
\mathcal{I}(\log s)\big|_{s=1} = \frac{1}{\sigma_{\mathrm{logits}}^2}\sum_{i=1}^{N_{\mathrm{eff}}}\!\left(\left.\frac{\partial Z_i^{\mathrm{exact}}}{\partial\log s}\right|_{s=1}\right)^2 = \frac{N_{\mathrm{eff}}\,\gamma_h^2\,c_{\mathrm{scale}}^2}{\sigma_{\mathrm{logits}}^2}.
\]
Since $\frac{\partial \log s}{\partial s}\big|_{s=1} = 1$, applying the Cram\'er--Rao inequality $\operatorname{Var}(\hat{s}) \ge \mathcal{I}(\log s)^{-1}$ yields \eqref{eq:crb_scale}. \qed
\end{proof}

For standard $\varepsilon_{\mathrm{LN}} = 10^{-5}$ and typical $\sigma_h^2 \approx 0.2\text{--}1.0$, a $1\%$ perturbation in $s$ alters logits by only $\sim 10^{-7}$---comparable to the \texttt{FP32} rounding floor itself. Accordingly, during post-hoc verification we fix the unique global orthogonal matrix $\mathbf{R} \in O(\deff)$ \emph{strictly from $\mathbf{W}_U$} via orthogonal Procrustes $\mathbf{R} = \arg\min_{\mathbf{Q}\in O(\deff)}\fnorm{\mathbf{Q} \widehat{\mathbf{W}}_U - \mathbf{W}_U}$~\cite{schonemann1966generalized}, estimate the single global residual-writer scale $s^\star = \arg\min_{s>0}\bigl(\fnorm{s \widehat{\mathbf{W}}_E \mathbf{R}^\top - \mathbf{W}_E}^2 + \fnorm{s \widehat{\mathbf{W}}_P \mathbf{R}^\top - \mathbf{W}_P}^2\bigr)$, and solve per-layer head/neuron/layer assignments via the Hungarian algorithm~\cite{kuhn1955hungarian}. Both canonical scale-aligned block errors and the raw scale deviation $|s^\star - 1|$ are reported separately. We numerically verify \Cref{lem:canonical} and \Cref{prop:symmetries} to relative error $<10^{-14}$ across all evaluated depths.

\section{Key Technical Obstacles and Core Insights}
\label{sec:insights}

Directly fitting a canonical student Transformer to discrete token--logits pairs via standard first- or second-order gradient optimization (\emph{naive end-to-end fitting}) fails: optimization stalls in high-error local minima with parameter block errors $>10^{-1}$ and near-$0\%$ exact head/neuron matching (consistent with lazy-kernel trapping theory~\cite{chizat2019lazy} and confirmed empirically by our naive-solver baselines in \Cref{sec:subfp32}). Below we unpack five geometric and optimization obstacles that arise across multi-layer depth $L$, width $(d, H, \dff)$, and finite precision $\calP$, explaining both the underlying theory and the insight that resolves each obstacle.

\subsection{Final Pre-LN Sphere Geometry and Noisy Ellipsoid Readout Recovery}
\label{sec:insight_readout}

A first obstacle is that end-to-end fitting optimizes the readout layer $(\mathbf{W}_U, \mathbf{b}_U)$ jointly with all internal blocks, leaving the solver free to drift along the $\frac{\deff(\deff-1)}{2}$ continuous zero-curvature directions of the global orthogonal gauge $O(\deff)$ while supervising a high-dimensional $V$-way output space. Prior readout attacks either recover only the column space of $\mathbf{W}_U$ up to an invertible matrix in $GL(d)$ via SVD~\cite{carlini2024stealing,finlayson2024logits} or rely on exact \texttt{FP64}/continuous perturbations~\cite{tang2026gpt2,chen2026discrete}.

Our geometric observation is that in a Pre-LN Transformer, the final LayerNorm forces every normalized hidden vector $\mathbf{u}_f = \sfNorm_{\deff}(\tilde{\mathbf{h}}^{(L)}) \in \R^{\deff}$ to lie near a sphere of known radius $\sqrt{d}$:
\begin{equation}
\norm{\mathbf{u}_f}_2^2 = \frac{d\,\norm{\tilde{\mathbf{h}}^{(L)}}_2^2}{\norm{\tilde{\mathbf{h}}^{(L)}}_2^2 + d\varepsilon_{\mathrm{LN}}} = d - O\!\left(\frac{d\varepsilon_{\mathrm{LN}}}{\sigma_h^2}\right) \approx d.
\label{eq:sphere_constraint}
\end{equation}
Because the readout map $\mathbf{z} = \mathbf{W}_U^\top \mathbf{u}_f + \mathbf{b}_U \in \R^V$ ($V \gg \deff$) is a linear transformation of this sphere, the queried logits trace a $\deff$-dimensional \emph{ellipsoid} inside $\R^V$. Centered SVD first isolates the $\deff$-dimensional affine subspace $(\mathbf{Q}_U, \mathbf{z}_0)$. Whitening the subspace coordinates removes singular-value ill-conditioning so that fitting a single Frobenius-invariant quadric $\mathbf{y}^\top \mathbf{G} \mathbf{y} + 2\mathbf{g}^\top \mathbf{y} + \kappa = 0$---followed by QR-triangularized nonlinear geometric refinement to suppress finite-precision rounding noise---algebraically recovers $(\mathbf{W}_U, \mathbf{b}_U)$ and every hidden state $\mathbf{u}_f(\mathbf{x})$ up to a single orthogonal gauge $\mathbf{R} \in O(\deff)$. Freezing $(\mathbf{W}_U, \mathbf{b}_U)$ during inner-layer recovery eliminates $O(\deff)$ gauge drift and compresses the supervision target from $V$ logits down to $\deff$ hidden coordinates.

\subsection{Smooth-GELU Lazy-vs.-Rich Phase Transition and Unbiased Pruning}
\label{sec:insight_rich}

Unlike piecewise-linear ReLU networks, smooth $\sfGELU$ units have no piecewise-linear activation boundaries to locate via differential probing. Consequently, training an exact-width student from standard random initialization falls into the \emph{lazy NTK regime}~\cite{jacot2018neural,chizat2019lazy}: weights remain near initialization and fit the data through linear combinations of fixed random features, yielding near-$0\%$ exact head and neuron recovery.

Entering the \emph{rich feature-learning regime}---where individual student units align one-to-one with true target units---requires two ingredients: small-scale weight initialization for internal blocks, and closed-form ridge regression to initialize the embeddings $(\mathbf{W}_E, \mathbf{W}_P)$ directly inside Stage-1's recovered orthogonal frame. Yet even in the rich regime, exact-width optimization still stalls once FFN width becomes overcomplete ($\dff \ge 2d$), because competing neurons get trapped in split or partially merged basins. Temporarily widening each layer to overparameterized slots ($H_{\mathrm{over}} > H$, $\dff^{\mathrm{over}} > \dff$) gives true heads and neurons room to form without slot contention. To return to exact width without distorting the learned weights, we introduce \emph{Exact-Cardinality Excess-$L_1$} regularization: sorting unit magnitudes per layer and penalizing \emph{only} the surplus slots ranked beyond $H$ and $\dff$. Surplus slots decay to zero, while the top-$H$ heads and top-$\dff$ neurons incur \emph{zero shrinkage bias}, allowing zero-shock pruning.

\subsection{Depth-Induced Residual Commutativity and Cross-Layer Transport}
\label{sec:insight_depth}

As network depth $L$ increases, a structural obstacle emerges that does not appear in shallow models. In Pre-LN Transformers with depth-aware residual scaling $\epsilon = O(1/\sqrt{L})$, adjacent layer transformations $\mathcal{F}_\ell$ and $\mathcal{F}_{\ell+1}$ commute to first order:
\begin{equation}
(\mathbf{I} + \epsilon \mathcal{F}_{\ell+1}) \circ (\mathbf{I} + \epsilon \mathcal{F}_\ell) = \mathbf{I} + \epsilon(\mathcal{F}_\ell + \mathcal{F}_{\ell+1}) + O\!\left(\epsilon^2 [\mathcal{F}_{\ell+1}, \mathcal{F}_\ell]\right).
\label{eq:commutator}
\end{equation}
Because the ordering signal distinguishing whether a head belongs to layer $\ell$ or layer $\ell \pm 1$ is only second order $O(1/L)$, true attention heads emerge unevenly across layers during early optimization (\emph{depth scrambling}): some layers collect more than $H$ true heads while neighbors remain underfilled. Applying per-layer pruning prematurely then triggers \emph{vacancy gridlock}---overcrowded layers are forced to discard genuine heads while underfilled layers retain noise.

We address depth scrambling and vacancy gridlock through three transport steps: (a)~apply \emph{Global-$(LH)$ sparsity} across all $L H_{\mathrm{over}}$ head slots simultaneously so all $LH$ true heads emerge free of per-layer quotas; (b)~rebalance layer head counts back to $[H,\dots,H]$ by transporting excess heads across adjacent layer boundaries via \emph{1D Optimal Transport}, choosing each move strictly by held-out internal validation error; and (c)~temporarily expand each layer with \emph{neighbor-layer head clones} (copying heads from layers $\ell\pm 1$ alongside self and fresh slots) and train briefly without sparsity (\emph{commutator tunneling}) before final condensation, letting any $\pm 1$-displaced head migrate to its true layer.

\subsection{GELU Parity Sign-Flip Traps and Lossless Local Escape}
\label{sec:insight_gelu}

Prior cryptanalyses of smooth activations exploit the exact odd--even decomposition of $\sfGELU$~\cite{asselineau2026nonlinear,hasan2026curvature}:
\begin{equation}
\sfGELU(-z) = \sfGELU(z) - z.
\label{eq:gelu_flip}
\end{equation}
In black-box multi-layer extraction, \eqref{eq:gelu_flip} creates an optimization trap. If a student FFN neuron converges with inverted sign $(\mathbf{w}_{\mathrm{in},j}, b_{\mathrm{in},j}) \mapsto (-\mathbf{w}_{\mathrm{in},j}, -b_{\mathrm{in},j})$, its output changes only by an \emph{affine} function of its LayerNorm input $\mathbf{u}_2$. Sibling neurons, the layer bias $\mathbf{b}_{\mathrm{out}}^{(\ell)}$, and downstream residual layers partially absorb this linear shift, locking the solver into a narrow local minimum that continuous gradient descent does not cross. Moreover, when a target neuron has both small input norm $\norm{\mathbf{w}_{\mathrm{in},j}}_2$ and near-zero bias $|b_{\mathrm{in},j}| \approx 0$, the odd-asymmetry signal distinguishing its true sign from the inverted basin becomes weak, leaving near-degenerate traps even close to the floating-point floor.

Naive fixes fail as total neuron count $L\dff$ grows: re-initializing an entire FFN layer destroys already-converged neurons, while heuristic top-$k$ sign-flip checks suffer blind spots when only a few flipped units remain. We resolve both issues through two complementary lossless operators:
(a)~\emph{Lossless Per-Layer Twin+Fresh Re-Expansion}, which caches the pre-FFN residual state $\mathbf{M}^{(\ell)}$ (avoiding redundant forward passes through layers $0\dots\ell-1$), preserves all $\dff$ existing neurons in layer $\ell$, appends their exact sign-flipped twins $(-\mathbf{W}_{\mathrm{in}}, -\mathbf{b}_{\mathrm{in}})$ plus fresh slots, condenses back to $\dff$ with regularization scaled to current validation error, and rolls back unless validation MSE strictly improves; and
(b)~\emph{Closed-Form OLS-Compensated Sign-Flip Escape}, which pairs every candidate neuron sign flip with an immediate closed-form ridge least-squares refit of $(\mathbf{W}_{\mathrm{out}}^{(\ell)}, \mathbf{b}_{\mathrm{out}}^{(\ell)})$ to cancel the $-z$ linear jump of \eqref{eq:gelu_flip}. Because each candidate update takes under a millisecond and reuses cached prefixes, this scales to a $100\%$ exhaustive $O(L\dff)$ screen with zero heuristic blind spots.

\subsection{Decoupled Radial-Bias Removal and Inter-Layer Bias Conditioning}
\label{sec:insight_polish}

Two precision and statistical effects govern final convergence near the online rounding floor. First, because Stage-1 ellipsoid readout fitting enforces exact radius $\norm{\mathbf{u}_f}_2^2 = d$, its hidden-state targets inherit a small $O(\varepsilon_{\mathrm{LN}}/\sigma_h^2)$ radial bias from \eqref{eq:sphere_constraint}. However, unfreezing $(\mathbf{W}_U, \mathbf{b}_U)$ too early re-introduces $O(\deff)$ rotational drift. We therefore decouple second-order \texttt{FP64} polishing into two phases: first keep $(\mathbf{W}_U, \mathbf{b}_U)$ \emph{frozen} and polish all internal blocks on $\mathbf{U}_f$ until they reach the online noise floor with zero gauge drift; only then unfreeze all parameters and polish jointly on raw logits $\mathbf{Z}$ to remove the ellipsoid radial bias.

Second, across deep residual stacks, adjacent layer biases $(\mathbf{b}_{\mathrm{out}}^{(\ell)}, \mathbf{b}_O^{(\ell+1)})$ couple along weakly conditioned slow modes whose finite-sample estimation error shrinks only as $O(1/\sqrt{N_{\mathrm{opt}}})$. Evaluating second-order steps on a small mini-subset leaves residual bias variance even at small training loss; accumulating exact gradients over the entire queried training set via microbatching removes this subset variance at zero extra GPU memory cost.

\section{Unified Multi-Stage Extraction Framework}
\label{sec:method}

Building directly on the five insights of \Cref{sec:insights}, we present our unified five-stage black-box extraction framework for depth $L$, width $(d, H, \dff)$, and native precision $\calP$. From a cryptanalytic standpoint, classical layer-by-layer algebraic peeling (as used on ReLU networks or continuous \texttt{FP64} Transformers) is precluded here because discrete token inputs disallow infinitesimal $\delta \to 0$ finite differences and smooth GELU plus native rounding remove exact critical hyperplanes. Our framework therefore adopts a hybrid structure separating \emph{algebraic/closed-form inversion stages}---Stage~1 quadric ellipsoid readout solving, Stage~2 closed-form ridge embedding alignment in the recovered $O(\deff)$ frame, and Stage~3C closed-form OLS cancellation of the GELU parity shift---from \emph{symmetry-breaking and continuous refinement stages} (Stages~3A, 3B, and~4) that resolve discrete head/neuron/layer permutations and polish all blocks to the online rounding floor. All symbolic acceptance and regularization constants ($\delta_{\mathrm{seed}}, \eta_{\mathrm{tun}}, \eta_{\mathrm{glob}}, \eta_{\mathrm{surg}}, \eta_{\mathrm{sf}}, \tau_{\mathrm{dup}}, \alpha_{\mathrm{down}}, \mathrm{va}_0, \rho_{\min}$) are tabulated in \Cref{app:hparams}.

\subsection{High-Level Architecture}
\label{sec:framework}

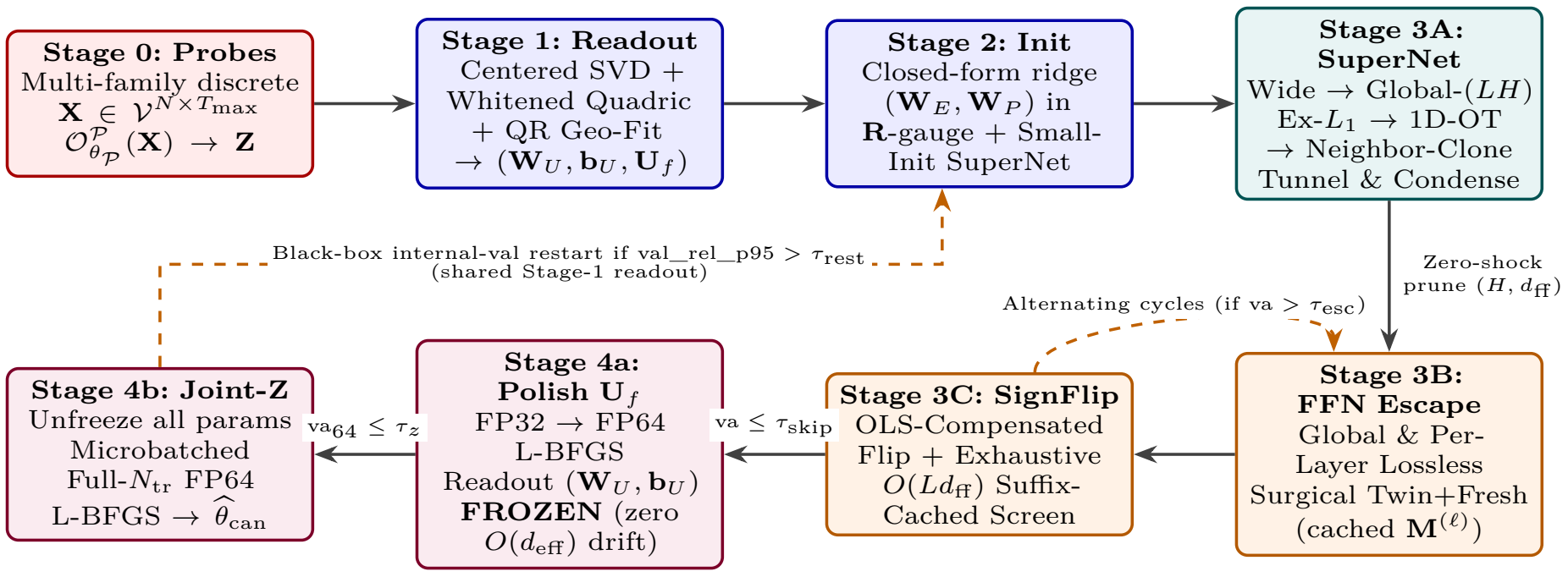
\begin{figure}[t]
\centering
\resizebox{\textwidth}{!}{%
\begin{tikzpicture}[
    node distance=0.95cm and 0.95cm,
    box/.style={rectangle, rounded corners=3pt, draw=black!75, thick, minimum height=1.18cm, text width=2.65cm, align=center, font=\scriptsize},
    oracle/.style={box, fill=red!8, draw=red!65!black},
    s1/.style={box, fill=blue!8, draw=blue!65!black},
    s3/.style={box, fill=teal!9, draw=teal!65!black},
    s3b/.style={box, fill=orange!10, draw=orange!70!black},
    s4/.style={box, fill=purple!8, draw=purple!65!black},
    arr/.style={-{Stealth[length=2.2mm]}, thick, draw=black!75},
    darr/.style={-{Stealth[length=2.2mm]}, thick, dashed, draw=orange!75!black},
    elbl/.style={font=\tiny, align=center, fill=white, inner sep=1.2pt}
]
\node[oracle] (probes) {\textbf{Stage 0: Probes}\\Multi-family discrete $\mathbf{X}\in\mathcal{V}^{N\times T_{\max}}$\\$\calO_{\theta_{\calP}}^{\calP}(\mathbf{X})\to \mathbf{Z}$};
\node[s1, right=of probes] (stage1) {\textbf{Stage 1: Readout}\\Centered SVD + Whitened Quadric + QR Geo-Fit\\$\to (\mathbf{W}_U,\mathbf{b}_U,\mathbf{U}_f)$};
\node[s1, right=of stage1] (stage2) {\textbf{Stage 2: Init}\\Closed-form ridge $(\mathbf{W}_E,\mathbf{W}_P)$ in $\mathbf{R}$-gauge + Small-Init SuperNet};
\node[s3, right=of stage2] (stage3a) {\textbf{Stage 3A: SuperNet}\\Wide $\to$ Global-$(LH)$ Ex-$L_1$ $\to$ 1D-OT $\to$ Neighbor-Clone Tunnel \& Condense};

\node[s3b, below=1.42cm of stage3a] (stage3b) {\textbf{Stage 3B: FFN Escape}\\Global \& Per-Layer Lossless Surgical Twin+Fresh (cached $\mathbf{M}^{(\ell)}$)};
\node[s3b, left=of stage3b] (stage3c) {\textbf{Stage 3C: SignFlip}\\OLS-Compensated Flip + Exhaustive $O(L\dff)$ Suffix-Cached Screen};
\node[s4, left=of stage3c] (stage4a) {\textbf{Stage 4a: Polish $\mathbf{U}_f$}\\FP32 $\to$ FP64 L-BFGS\\Readout $(\mathbf{W}_U,\mathbf{b}_U)$ \textbf{FROZEN} (zero $O(\deff)$ drift)};
\node[s4, left=of stage4a] (stage4b) {\textbf{Stage 4b: Joint-$\mathbf{Z}$}\\Unfreeze all params\\Microbatched Full-$N_{\mathrm{tr}}$ FP64 L-BFGS $\to \widehat{\theta}_{\mathrm{can}}$};

\draw[arr] (probes) -- (stage1);
\draw[arr] (stage1) -- (stage2);
\draw[arr] (stage2) -- (stage3a);
\draw[arr] (stage3a) -- node[right,xshift=2pt,elbl]{Zero-shock\\prune $(H,\dff)$} (stage3b);
\draw[arr] (stage3b) -- (stage3c);
\draw[darr] ($(stage3c.north)+(0.52,0)$) .. controls +(0,0.52) and +(0,0.52) .. node[above,elbl]{Alternating cycles (if $\mathrm{va}>\tau_{\mathrm{esc}}$)} ($(stage3b.north)+(-0.52,0)$);
\draw[arr] (stage3c) -- node[above,yshift=3pt,elbl]{$\mathrm{va}\le\tau_{\mathrm{skip}}$} (stage4a);
\draw[arr] (stage4a) -- node[above,yshift=3pt,elbl]{$\mathrm{va}_{64}\le\tau_z$} (stage4b);

\coordinate (mid_y) at ($(stage1.south)!0.50!(stage4a.north)$);
\coordinate (s2_in) at ($(stage2.south)+(-0.35,0)$);
\draw[darr] (stage4b.north) -- (stage4b.north |- mid_y) -- (s2_in |- mid_y) -- (s2_in);
\node[elbl] at (stage1.south |- mid_y) {Black-box internal-val restart if $\mathrm{val\_rel\_p95} > \tau_{\mathrm{rest}}$\\[-1pt](shared Stage-1 readout)};
\end{tikzpicture}%
}
\caption{Unified five-stage black-box extraction architecture for an $L$-layer Pre-LN GPT-2-style model under native precision $\calP$. Online oracle interaction occurs exclusively in Stage~0; Stages~1--4 execute entirely offline using only the collected $(\mathbf{X},\mathbf{Z})$ dataset and an internal validation split.}
\label{fig:pipeline}
\end{figure}

\Cref{fig:pipeline} and \Cref{alg:overall} present the unified attack pipeline. Online interaction occurs \emph{exclusively} in Stage~0 via a single non-adaptive batch of $N$ discrete sequences; Stages~1--4 run completely offline. Every control decision---1D-OT head moves, conditional tunnel retry, Surgical Twin+Fresh rollback, SignFlip acceptance, \texttt{FP64}/Full-$\mathbf{Z}$ gating, and deterministic restarts---is driven strictly by held-out internal validation error on $(\mathbf{X}_{\mathrm{va}}, \mathbf{U}_{f,\mathrm{va}}, \mathbf{Z}_{\mathrm{va}})$. Note that for shallow networks where heads naturally balance per layer and internal validation error drops below gating thresholds, the depth-unscrambling transport and surgical escape sub-stages are skipped automatically.

\begin{algorithm}[!t]
\scriptsize
\caption{Unified Five-Stage Black-Box Extraction of an $L$-Layer Pre-LN GPT-2-Style Model}
\label{alg:overall}
\KwIn{Public architecture $\mathsf{arch}=(V,T_{\max},d,H,L,\dff,\varepsilon_{\mathrm{LN}})$, native-precision oracle $\calO^{\calP}_{\theta_{\calP}}$, seed $s_a$, budget parameters}
\KwOut{Recovered canonical model $\widehat{\theta}_{\mathrm{can}}$ in \texttt{FP64}}
\tcp{Stage 0: Strictly Discrete Non-Adaptive Online Query Acquisition}
Generate deduplicated multi-family sequences $(\mathbf{X}_{\mathrm{all}}, \mathcal{I}_{\mathrm{tr}}, \mathcal{I}_{\mathrm{va}}) \leftarrow \mathsf{GenAllPosProbes}(\mathsf{arch}, s_a, N)$\;
Query oracle once: $\mathbf{Z}_{\mathrm{all}} \leftarrow \calO^{\calP}_{\theta_{\calP}}(\mathbf{X}_{\mathrm{all}}) \in \calP^{N\times T_{\max}\times V}$\;
Partition $(\mathbf{X}_{\mathrm{tr}}, \mathbf{Z}_{\mathrm{tr}})$ and $(\mathbf{X}_{\mathrm{va}}, \mathbf{Z}_{\mathrm{va}})$; subsample $M$ training logit vectors $\mathbf{Z}_{\mathrm{s1}}$\;
\tcp{Stage 1: Algebraic + Geometric Readout Recovery (shared across restarts)}
$(\mathbf{W}_U, \mathbf{b}_U, \mathbf{Q}_U, \mathbf{z}_0, \mathbf{A}, \mathbf{c}) \leftarrow \mathsf{Stage1Readout}(\mathbf{Z}_{\mathrm{s1}}, d)$ \tcp*{\Cref{alg:stage1}}
Project targets: $\mathbf{U}_{f,\mathrm{tr}} \leftarrow ((\mathbf{Z}_{\mathrm{tr}} - \onevec \mathbf{z}_0^\top) \mathbf{Q}_U) \mathbf{A}^\top + \onevec \mathbf{c}^\top$, \quad $\mathbf{U}_{f,\mathrm{va}} \leftarrow ((\mathbf{Z}_{\mathrm{va}} - \onevec \mathbf{z}_0^\top) \mathbf{Q}_U) \mathbf{A}^\top + \onevec \mathbf{c}^\top$\;
\For{$r = 0, 1, \dots, R_{\max}$}{
    Derive deterministic attempt seed $s_{\mathrm{att}} \leftarrow s_a + \delta_{\mathrm{seed}}\,r$\;
    \tcp{Stage 2: Gauge-Aligned Ridge Init + Overparameterized SuperNet}
    $(\mathbf{W}_E^{(0)}, \mathbf{W}_P^{(0)}) \leftarrow \mathsf{FitAdditiveRidge}(\mathbf{X}_{\mathrm{tr}}, \mathbf{U}_{f,\mathrm{tr}}, \lambda)$\;
    Initialize $\mathcal{M}_{\mathrm{over}}$ with $(H_{\mathrm{over}}, \dff^{\mathrm{over}}) = (m_h H, m_f \dff)$ and $(\mathbf{W}_U, \mathbf{b}_U)$ frozen\;
    \tcp{Stage 3A: SuperNet Exploration, Depth Disentanglement \& Zero-Shock Prune}
    Wide low-reg exploration $\to$ Global-$(LH)$ head Excess-$L_1$ $\to$ $\sfOT$ head rebalance (\Cref{alg:ot1d})\;
    Cross-layer Neighbor-Clone expansion ($3H+2$ slots) $\to$ Commutator Tunneling + Staggered Excess-$L_1$ Condense $\to$ Merge-Prune to $\mathcal{M}_{\mathrm{exact}}$ + short FP32 L-BFGS\;
    \If{$\mathrm{va}(\mathcal{M}_{\mathrm{exact}}) > \tau_{\mathrm{tun}}$}{Run conditional 2nd Neighbor-Clone Tunnel pass (accept iff $\mathrm{va}_{\mathrm{cand}} < \eta_{\mathrm{tun}}\,\mathrm{va}$)\;}
    \tcp{Stages 3B \& 3C: Alternating Lossless FFN Escape \& OLS SignFlip}
    \For{$\mathrm{cyc} = 1, \dots, C_{\mathrm{esc}}$}{
        \If{$\mathrm{va} \le \tau_{\mathrm{esc}}$}{\textbf{break}\;}
        Global Twin+Fresh FFN re-expansion (accept iff $\mathrm{va}_{\mathrm{cand}} < \eta_{\mathrm{glob}}\,\mathrm{va}$)\;
        Cumulative OLS SignFlip $\to$ Per-Layer Lossless Surgical Twin+Fresh (\Cref{alg:surgtf})\;
        \If{$\tau_{\mathrm{esc}} < \mathrm{va} < \tau_{\mathrm{exh}}$}{Run Exhaustive $L\dff$-Neuron Suffix-Cached OLS SignFlip (\Cref{alg:signflip})\;}
    }
    \tcp{Stage 4: Gauge-Locked FP64 Polishing}
    \If{$\mathrm{va} \le \tau_{\mathrm{skip64}}$}{
        FP32 L-BFGS $\to$ FP64 L-BFGS on $\mathbf{U}_{f,\mathrm{tr}}$ with $(\mathbf{W}_U, \mathbf{b}_U)$ \textbf{frozen}\;
        \If{$\mathrm{va}_{64} \le \tau_{z}$}{Unfreeze all parameters; run FP64 Joint-$\mathbf{Z}$ L-BFGS (+ microbatched full-$N_{\mathrm{tr}}$ Joint-$\mathbf{Z}$ if $\mathrm{va}_{64} \le \tau_{\mathrm{full}}$)\;}
    }
    Keep best candidate $\widehat{\theta}_{\mathrm{can}}$ by internal validation logits $\mathrm{rel\_p95}$; \textbf{break} if $\mathrm{rel\_p95} \le \tau_{\mathrm{rest}}$\;
}
\Return $\widehat{\theta}_{\mathrm{can}}$\;
\end{algorithm}

\subsection{Step-by-Step Algorithmic Breakdown}
\label{sec:steps}

\subsubsection{Step 1: Multi-Family Discrete-Token Probe Generation.}
To maximize Fisher information across vocabulary embeddings, positional offsets, attention commutators, and nonlinear FFN activations under a fixed query budget, we generate $N$ deduplicated sequences $\mathbf{X}_{\mathrm{all}} \in \mathcal{V}^{N \times T_{\max}}$ combining four families:
\begin{enumerate}[leftmargin=1.5em,itemsep=1pt]
    \item \emph{Position-0 Complete Vocabulary Sweep ($V$ anchor rows, kept in train):} For each $v \in \mathcal{V}$, set $x_0 = v$ and draw $x_{1:T_{\max}-1}$ uniformly from $\mathcal{V}$. By causal masking, position $t=0$ yields exact length-1 logits for every token, directly anchoring $\mathbf{W}_E[v] + \mathbf{W}_P[0]$ free of Q/K softmax mixing.
    \item \emph{Paired Single-Token Substitution Probes ($20\%$ of $N$):} Sequence pairs $(\mathbf{x}, \mathbf{x}')$ differing at a single random position $t^\star \in \{0,\dots,T_{\max}-1\}$ ($x'_{t^\star} \neq x_{t^\star}$), serving as discrete finite differences that sharpen causal Jacobian gradients through all $L$ layers.
    \item \emph{Repeated / Periodic Structured Probes ($5\%$ of $N$):} Equal mixtures of sparse-mutation constant sequences, 2-periodic sequences $(a,b,a,b,\dots)$, and 3-periodic patterns $(a,b,c,\dots)$, breaking isotropic attention averaging to separate content- vs.\ position-selective heads.
    \item \emph{Uniform i.i.d.\ Fill (remaining rows):} Uniform sequences ensuring isotropic coverage across all $T_{\max}$ positions.
\end{enumerate}
From the non-anchor rows, $N_{\mathrm{va}}$ sequences are held out as the strictly disjoint internal validation split.

\subsubsection{Step 2: Algebraic and Geometric Stage-1 Readout Recovery.}
Given $M > \frac{\deff(\deff+1)}{2} + \deff + 5$ sampled logit rows $\mathbf{Z} \in \R^{M\times V}$ cast to \texttt{FP64}, \Cref{alg:stage1} recovers $(\mathbf{W}_U, \mathbf{b}_U)$ and $\mathbf{U}_f$ up to a single $\mathbf{R}\in O(\deff)$. The $\sqrt{2}$ off-diagonal scaling in $\mathbf{\Phi}$ equates the Euclidean norm of the quadric vector to $\fnorm{\mathbf{G}}$, ensuring rotational invariance; coordinate whitening eliminates singular-value ill-conditioning; and QR-triangularizing $\mathbf{A}_w$ before Trust-Region Reflective Levenberg--Marquardt removes the $\frac{\deff(\deff-1)}{2}$-dimensional $O(\deff)$ nullspace of the geometric Jacobian. We first establish exact algebraic identifiability in the noiseless limit.

\begin{proposition}[Exact Algebraic Readout Recovery up to $O(\deff)$]
\label{prop:stage1_readout}
Let $\mathbf{Z} = \mathbf{U}_f \mathbf{W}_U + \onevec_M \mathbf{b}_U^\top \in \R^{M \times V}$ ($V > \deff = d-1$) be exact noiseless logits ($\varepsilon_{\mathrm{LN}} = 0$) generated by a full-row-rank readout matrix $\mathbf{W}_U \in \R^{\deff \times V}$ from hidden vectors $\{\mathbf{u}_{f,m}\}_{m=1}^M \subset \R^{\deff}$ (with rows $\mathbf{u}_{f,m}^\top$ forming $\mathbf{U}_f$) satisfying $\norm{\mathbf{u}_{f,m}}_2^2 = d$ and affinely spanning $\R^{\deff}$. Let $\mathbf{Z}_c = \mathbf{Z} - \onevec_M \mathbf{z}_0^\top$ have rank-$\deff$ economy SVD $\mathbf{U}_s \mathbf{\Sigma}_s \mathbf{V}_s^\top$ with $\mathbf{Q}_U = \mathbf{V}_s[:,1:\deff]$ and whitened coordinates $\mathbf{Y}_w = \sqrt{M}\,\mathbf{U}_s[:,1:\deff]$. If the quadric design matrix $\mathbf{\Phi}(\mathbf{Y}_w) \in \R^{M \times D_q}$ ($D_q = \frac{\deff(\deff+1)}{2} + \deff + 1$) has rank $D_q - 1$ (requiring $M \ge D_q$ points in general quadratic position), then \Cref{alg:stage1} uniquely recovers $(\mathbf{W}_U, \mathbf{b}_U)$ and $\mathbf{U}_f$ up to a single orthogonal matrix $\mathbf{R} \in O(\deff)$:
\[
\widehat{\mathbf{W}}_U = \mathbf{R} \mathbf{W}_U, \qquad \widehat{\mathbf{b}}_U = \mathbf{b}_U, \qquad \widehat{\mathbf{U}}_f = \mathbf{U}_f \mathbf{R}^\top \;\; (\text{i.e., } \widehat{\mathbf{u}}_{f,m} = \mathbf{R}\mathbf{u}_{f,m}).
\]
\end{proposition}

\begin{proof}
Because $\{\mathbf{u}_{f,m}\}$ affinely spans $\R^{\deff}$ and $\operatorname{rank}(\mathbf{W}_U) = \deff$, the centered matrix $\mathbf{Z}_c = (\mathbf{U}_f - \onevec_M \bar{\mathbf{u}}_f^\top) \mathbf{W}_U$ has exact rank $\deff$, and the columns of $\mathbf{Q}_U$ form an orthonormal basis of $\operatorname{row}(\mathbf{W}_U)$, so $\mathbf{W}_U = \mathbf{W}_U \mathbf{Q}_U \mathbf{Q}_U^\top$ with $\mathbf{B} := \mathbf{W}_U \mathbf{Q}_U \in GL(\deff)$. Since $\mathbf{Z}_c \mathbf{Q}_U = \mathbf{Y}_w \operatorname{diag}(\mathbf{s}_{\mathrm{sc}}) = (\mathbf{U}_f - \onevec_M \bar{\mathbf{u}}_f^\top) \mathbf{B}$, setting $\mathbf{A}_w^\star := (\mathbf{B}^{-1})^\top \operatorname{diag}(\mathbf{s}_{\mathrm{sc}}) \in GL(\deff)$ and $\mathbf{c}^\star := \bar{\mathbf{u}}_f \in \R^{\deff}$ gives the exact affine relation $\mathbf{u}_{f,m} = \mathbf{A}_w^\star \mathbf{y}_m + \mathbf{c}^\star$ (viewed as column vectors) for every row $\mathbf{y}_m^\top = (\mathbf{Y}_w)_{m,:}$. Substituting into $\norm{\mathbf{u}_{f,m}}_2^2 = d$ yields
\[
\mathbf{y}_m^\top \mathbf{G}^\star \mathbf{y}_m + 2(\mathbf{g}^\star)^\top \mathbf{y}_m + \kappa^\star = 0,
\]
with $\mathbf{G}^\star = (\mathbf{A}_w^\star)^\top \mathbf{A}_w^\star \succ 0$, $\mathbf{g}^\star = (\mathbf{A}_w^\star)^\top \mathbf{c}^\star$, and $\kappa^\star = \norm{\mathbf{c}^\star}_2^2 - d$. Thus the quadric parameter vector $\mathbf{v}^\star$ lies in $\ker(\mathbf{\Phi}(\mathbf{Y}_w))$. Because $\operatorname{rank}(\mathbf{\Phi}(\mathbf{Y}_w)) = D_q - 1$, $\ker(\mathbf{\Phi}(\mathbf{Y}_w))$ is one-dimensional, so $\mathbf{v}_{\min}$ recovers $(\mathbf{G}^\star, \mathbf{g}^\star, \kappa^\star)$ up to a nonzero scalar $\alpha$. Since $\mathbf{G}^\star \succ 0$ has $\operatorname{tr}(\mathbf{G}^\star) > 0$, enforcing $\operatorname{tr}(\mathbf{G}) > 0$ fixes $\alpha > 0$. Moreover,
\[
\Delta = \mathbf{g}^\top \mathbf{G}^{-1} \mathbf{g} - \kappa = \alpha\bigl((\mathbf{g}^\star)^\top (\mathbf{G}^\star)^{-1} \mathbf{g}^\star - \kappa^\star\bigr) = \alpha\bigl(\norm{\mathbf{c}^\star}_2^2 - (\norm{\mathbf{c}^\star}_2^2 - d)\bigr) = \alpha d,
\]
so scaling by $\lambda = d/\Delta = \alpha^{-1}$ uniquely recovers $(\mathbf{G}, \mathbf{g}, \kappa) = (\mathbf{G}^\star, \mathbf{g}^\star, \kappa^\star)$. Factoring $\mathbf{A}_w = \mathbf{G}^{1/2}$ satisfies $\mathbf{A}_w^\top \mathbf{A}_w = (\mathbf{A}_w^\star)^\top \mathbf{A}_w^\star$, whence polar decomposition implies $\mathbf{A}_w = \mathbf{R} \mathbf{A}_w^\star$ for a unique $\mathbf{R} \in O(\deff)$. Consequently $\mathbf{c} = \mathbf{A}_w^{-\top} \mathbf{g}^\star = \mathbf{R} \mathbf{c}^\star$, unwhitening yields $\mathbf{A} = \mathbf{A}_w \operatorname{diag}(\mathbf{s}_{\mathrm{sc}}^{-1}) = \mathbf{R} (\mathbf{B}^{-1})^\top$, and
\[
\widehat{\mathbf{W}}_U = (\mathbf{Q}_U \mathbf{A}^{-1})^\top = \mathbf{R} \mathbf{B} \mathbf{Q}_U^\top = \mathbf{R} \mathbf{W}_U, \qquad \widehat{\mathbf{b}}_U = \mathbf{z}_0 - \widehat{\mathbf{W}}_U^\top \mathbf{c} = \mathbf{b}_U,
\]
with $\widehat{\mathbf{u}}_{f,m} = \mathbf{A}(\mathbf{Z}_c \mathbf{Q}_U)_m^\top + \mathbf{c} = \mathbf{R} \mathbf{u}_{f,m}$ (or $\widehat{\mathbf{u}}_{f,m}^\top = \mathbf{u}_{f,m}^\top \mathbf{R}^\top$ in row convention). \qed
\end{proof}

\begin{algorithm}[!t]
\scriptsize
\caption{Stage 1: Algebraic + Geometric Ellipsoid Readout Recovery}
\label{alg:stage1}
\KwIn{Logits matrix $\mathbf{Z} \in \R^{M\times V}$ cast to \texttt{FP64}, model dimension $d$ ($\deff = d-1$)}
\KwOut{Readout $(\mathbf{W}_U, \mathbf{b}_U)$, subspace basis $(\mathbf{Q}_U, \mathbf{z}_0)$, affine map $(\mathbf{A}, \mathbf{c})$, hidden states $\mathbf{U}_f$}
Center: $\mathbf{z}_0 \leftarrow \frac{1}{M}\sum_{m=1}^M \mathbf{Z}_{m,:}^\top$, \quad $\mathbf{Z}_c \leftarrow \mathbf{Z} - \onevec_M \mathbf{z}_0^\top$\;
Economy SVD: $\mathbf{Z}_c = \mathbf{U}_s \mathbf{\Sigma}_s \mathbf{V}_s^\top$; set $\mathbf{Q}_U \leftarrow \mathbf{V}_s[:, 1:\deff] \in \R^{V\times\deff}$\;
Whiten coordinates: $\mathbf{s}_{\mathrm{sc}} \leftarrow \operatorname{diag}(\mathbf{\Sigma}_s)[1:\deff]/\sqrt{M}$, \quad $\mathbf{Y}_w \leftarrow \sqrt{M}\,\mathbf{U}_s[:,1:\deff] \in \R^{M\times\deff}$ ($\frac{1}{M}\mathbf{Y}_w^\top \mathbf{Y}_w = \mathbf{I}_{\deff}$)\;
Build quadric matrix $\mathbf{\Phi} \in \R^{M \times (\deff(\deff+1)/2 + \deff + 1)}$ with rows $\boldsymbol{\phi}(\mathbf{y}) = \bigl(\{y_i^2\},\; \{\sqrt{2}\,y_i y_j\}_{i<j},\; 2\mathbf{y}^\top,\; 1\bigr)$\;
Compute smallest right singular vector $\mathbf{v}_{\min}$ of $\mathbf{\Phi}$; unpack symmetric $\mathbf{G}\in\R^{\deff\times\deff}$, $\mathbf{g}\in\R^{\deff}$, $\kappa\in\R$ satisfying $\mathbf{y}^\top \mathbf{G} \mathbf{y} + 2\mathbf{g}^\top \mathbf{y} + \kappa \approx 0$\;
Flip sign $(\mathbf{G},\mathbf{g},\kappa) \leftarrow -(\mathbf{G},\mathbf{g},\kappa)$ if $\operatorname{tr}(\mathbf{G}) < 0$\;
Eigendecompose $\mathbf{G} = \mathbf{Q} \operatorname{diag}(\boldsymbol{\mu}) \mathbf{Q}^\top$; clip $\mu_i \leftarrow \max(\mu_i, 10^{-6}\max_j|\mu_j|)$ if non-SPD\;
Pin exact radius $\norm{\mathbf{u}_f}_2^2 = d$: set $\Delta = \mathbf{g}^\top \mathbf{G}^{-1} \mathbf{g} - \kappa$, $\lambda \leftarrow d / \Delta$, and $(\mathbf{G}, \mathbf{g}, \boldsymbol{\mu}) \leftarrow \lambda(\mathbf{G}, \mathbf{g}, \boldsymbol{\mu})$\;
Factor $\mathbf{A}_w \leftarrow \mathbf{Q} \operatorname{diag}(\sqrt{\boldsymbol{\mu}}) \mathbf{Q}^\top$ and $\mathbf{c} \leftarrow \mathbf{Q} \operatorname{diag}(1/\sqrt{\boldsymbol{\mu}}) \mathbf{Q}^\top \mathbf{g}$ so $\norm{\mathbf{A}_w \mathbf{y} + \mathbf{c}}_2^2 \approx d$\;
\If{\textnormal{geometric\_refine}}{
    QR-factor $\mathbf{A}_w^\top = \mathbf{Q}_r \mathbf{R}_r$ with positive $\operatorname{diag}(\mathbf{R}_r)$ to break $O(\deff)$ gauge: $\mathbf{L}_0 \leftarrow \mathbf{R}_r^\top$, $\mathbf{c}_0 \leftarrow (\mathbf{L}_0 \mathbf{A}_w^{-1}) \mathbf{c}$\;
    Minimize $\sum_{m=1}^{M} (\norm{\mathbf{L} \mathbf{y}_m + \mathbf{c}'}_2^2 - d)^2$ over lower-triangular $\mathbf{L}$ and $\mathbf{c}'$ via Trust-Region Reflective LS; accept iff full-set radius RMS improves\;
}
Unwhiten: $\mathbf{A} \leftarrow \mathbf{A}_w \operatorname{diag}(\mathbf{s}_{\mathrm{sc}}^{-1})$, \quad $\mathbf{W}_U \leftarrow (\mathbf{Q}_U \mathbf{A}^{-1})^\top$, \quad $\mathbf{b}_U \leftarrow \mathbf{z}_0 - \mathbf{W}_U^\top \mathbf{c}$, \quad $\mathbf{U}_f \leftarrow (\mathbf{Z}_c \mathbf{Q}_U) \mathbf{A}^\top + \onevec_M \mathbf{c}^\top$\;
\Return $(\mathbf{W}_U, \mathbf{b}_U, \mathbf{Q}_U, \mathbf{z}_0, \mathbf{A}, \mathbf{c}, \mathbf{U}_f)$\;
\end{algorithm}

\subsubsection{Step 3: Stage-2 Gauge-Aligned Additive Initialization.}
Because residual skip connections propagate $\mathbf{W}_E[x_t] + \mathbf{W}_P[t]$ directly into $\mathbf{U}_f[n,t]$, we initialize $(\mathbf{W}_E, \mathbf{W}_P)$ directly in Stage-1's $O(\deff)$ frame by solving the closed-form $(V + T_{\max})\times(V + T_{\max})$ ridge normal equations for $\mathbf{U}_f[n,t] \approx \mathbf{W}_E[x_{n,t}] + \mathbf{W}_P[t]$ with ridge $\lambda = 10^{-3}$ plus a rank-1 centering term $\frac{1}{V}\onevec_V\onevec_V^\top$ on the vocabulary block, then enforcing $\frac{1}{V}\sum_v \mathbf{W}_E[v]=\mathbf{0}$ and rescaling $(\mathbf{W}_E, \mathbf{W}_P)$ to unit-order embedding RMS. Inner overparameterized blocks ($H_{\mathrm{over}} = m_h H$, $\dff^{\mathrm{over}} = m_f \dff$) use rich-regime small initialization with depth-scaled residual writers ($\mathbf{W}_O \propto 1/\sqrt{L m_h}$, $\mathbf{W}_{\mathrm{out}} \propto 1/\sqrt{L m_f}$, $\mathbf{b}_O = \mathbf{b}_{\mathrm{out}} = \mathbf{0}$).

\subsubsection{Step 4: Stage-3A Super-Network Exploration, Depth Disentanglement, and Zero-Shock Pruning.}
For every layer $\ell$, define scale-balanced multiplicative unit scores for head $a \in \{1,\dots,H_{\mathrm{over}}\}$ and neuron $j \in \{1,\dots,\dff^{\mathrm{over}}\}$:
\begin{equation}
\begin{aligned}
s^{\mathrm{head}}_{\ell,a} &= \sqrt{\fnorm{\mathbf{W}_{V,\ell,a}}^2 + 10^{-8}}\cdot\sqrt{\fnorm{\mathbf{W}_{O,\ell,a}}^2 + 10^{-8}}, \\
s^{\mathrm{ffn}}_{\ell,j} &= \sqrt{\norm{\mathbf{w}_{\mathrm{in},\ell,j}}_2^2 + b_{\mathrm{in},\ell,j}^2 + 10^{-8}}\cdot\sqrt{\norm{\mathbf{w}_{\mathrm{out},\ell,j}}_2^2 + 10^{-8}}.
\end{aligned}
\label{eq:unit_scores}
\end{equation}
Sorting scores descending per layer as $s^{\mathrm{head}}_{\ell,(1)} \ge \dots \ge s^{\mathrm{head}}_{\ell,(H_{\mathrm{over}})}$ and $s^{\mathrm{ffn}}_{\ell,(1)} \ge \dots \ge s^{\mathrm{ffn}}_{\ell,(\dff^{\mathrm{over}})}$, the \emph{Exact-Cardinality Excess-$L_1$} penalty is
\begin{equation}
\mathcal{R}_{\mathrm{ex}}(\ell) = \lambda_h(p)\sum_{k=H+1}^{H_{\mathrm{over}}} s^{\mathrm{head}}_{\ell,(k)} + \lambda_f(p)\sum_{k=\dff+1}^{\dff^{\mathrm{over}}} s^{\mathrm{ffn}}_{\ell,(k)},
\label{eq:excess_l1}
\end{equation}
where $p \in [0,1]$ denotes normalized training progress. Top-$H$ heads and top-$\dff$ neurons incur zero Excess-$L_1$ gradient, eliminating shrinkage bias. To avoid per-layer vacancy gridlock in deep models, Stage~3A executes four unified sub-steps:
\begin{enumerate}[label=(\roman*),leftmargin=1.5em,itemsep=1pt]
    \item \emph{Wide Low-Reg Discovery:} Adam on $\mathrm{MSE}(\mathbf{U}_f)$ with a small uniform stabilizer allows all $LH$ true heads to form anywhere across the $L H_{\mathrm{over}}$ slots.
    \item \emph{Global-$(LH)$ Head Excess-$L_1$:} Concatenating all $L H_{\mathrm{over}}$ head scores globally and penalizing only ranks $> LH$ separates the $LH$ true heads from $(m_h - 1)LH$ excess slots without per-layer gridlock.
    \item \emph{1D Cumulative-Excess Optimal Transport (\Cref{alg:ot1d} in \Cref{app:pseudocode}):} Within-layer duplicate heads ($\cos(\mathrm{vec}(\mathbf{M}_{QK}, \mathbf{r}_K)) > \tau_{\mathrm{dup},h}$) are merged via rank-$\dhdim$ SVD of $\mathbf{M}_{OV,a} + \mathbf{M}_{OV,b}$; the global top-$LH$ heads are then transported across adjacent boundaries $(\ell \leftrightarrow \ell+1)$ along the cumulative excess profile $E_\ell = \sum_{j=0}^\ell(|S_j|-H)$ to exact $[H,\dots,H]$ counts, selecting every moved head strictly by minimum internal validation MSE.
    \item \emph{Cross-Layer Neighbor-Clone Commutator Tunneling \& Staggered Condense:} Each layer is expanded to $3H+2$ head slots---self ($\mathbf{W}_O$ scale $1.0$), clones of layers $\ell-1$ and $\ell+1$ ($\mathbf{W}_O=\mathbf{0}$), plus 2 fresh slots---with wide $m_f\dff$ FFN slots. A zero-Excess-$L_1$ tunneling phase with decaying $\fnorm{\mathbf{W}_O}^2$ regularization lets $\pm 1$-displaced heads migrate continuously via commutator gradients, followed by depth-staggered per-layer Head Excess-$L_1$ and FFN Excess-$L_1$, zero-shock merge-pruning back to exact $(H,\dff)$, and a short \texttt{FP32} L-BFGS polish. If validation MSE still exceeds $\tau_{\mathrm{tun}}$, one conditional retry pass resolves any remaining straggler head. (For shallow regimes where per-layer counts balance directly under simultaneous staggered Excess-$L_1$, steps~(i)--(iii) reduce to a single simultaneous pass.)
\end{enumerate}

\subsubsection{Step 5: Stages 3B \& 3C --- Lossless Surgical Twin+Fresh and OLS Sign-Flip Escape.}
Once all $LH$ attention heads lock to exact layers, alternating escape cycles clear remaining GELU sign-flip and coupled FFN traps using three black-box operators:
\begin{enumerate}[leftmargin=1.5em,itemsep=1pt]
    \item \emph{Global Twin+Fresh FFN Re-Expansion:} Merges near-duplicate neurons ($\cos > \tau_{\mathrm{dup},f}$), expands every layer to $2\dff + n_{\mathrm{fresh}}$ slots (existing + exact sign-flipped twins $(-\mathbf{W}_{\mathrm{in}}, -\mathbf{b}_{\mathrm{in}})$ with small $\mathbf{W}_{\mathrm{out}}$ + fresh slots), condenses with Excess-$L_1$, and accepts iff $\mathrm{va}_{\mathrm{cand}} < \eta_{\mathrm{glob}}\,\mathrm{va}$.
    \item \emph{Per-Layer Lossless Surgical Twin+Fresh Sweep (\Cref{alg:surgtf}):} Alternates top-down and bottom-up sweeps over $\ell \in \{0,\dots,L-1\}$. Precomputing and caching the pre-FFN residual tensor $\mathbf{M}^{(\ell)}$ skips layers $0\dots\ell-1$ entirely. Layer $\ell$ alone expands to $2\dff + n_{\mathrm{fresh}}$ slots while downstream suffix blocks co-adapt at learning-rate ratio $\alpha_{\mathrm{down}}$; regularization scales adaptively as $\rho = \operatorname{clip}(\mathrm{va}/\mathrm{va}_0, \rho_{\min}, 1.0)$ so faint residual signals are not masked. Pruning back to $\dff$ and suffix L-BFGS are accepted strictly if $\mathrm{va}_{\mathrm{cand}} < \eta_{\mathrm{surg}}\,\mathrm{va}$, otherwise restored from snapshot.
    \item \emph{OLS-Compensated Sign-Flip \& Exhaustive $O(L\dff)$ Suffix Screen (\Cref{alg:signflip} in \Cref{app:pseudocode}):} Using cached layer FFN inputs $\mathbf{X}_{\mathrm{LN2}}^{(\ell)}$ and pre-flip outputs $\mathbf{Y}_{\mathrm{FFN}}^{(\ell)}$, flipping neuron $j$ immediately recomputes $(\mathbf{W}_{\mathrm{out}}^{(\ell)}, \mathbf{b}_{\mathrm{out}}^{(\ell)})$ via closed-form ridge OLS ($\lambda_{\mathrm{OLS}}=10^{-4}$):
    \begin{equation}
    \begin{aligned}
    \begin{bmatrix} \widehat{\mathbf{W}}_{\mathrm{out}}^{(\ell)} \\ (\widehat{\mathbf{b}}_{\mathrm{out}}^{(\ell)})^\top \end{bmatrix} &= \bigl(\mathbf{A}^\top \mathbf{A} + \lambda_{\mathrm{OLS}} n \mathbf{I}\bigr)^{-1} \mathbf{A}^\top \mathbf{Y}_{\mathrm{FFN}}^{(\ell)}, \\
    \mathbf{A} &= \bigl[\,\sfGELU\bigl(\mathbf{X}_{\mathrm{LN2}}^{(\ell)} \widetilde{\mathbf{W}}_{\mathrm{in}}^{(\ell)} + \onevec_n (\widetilde{\mathbf{b}}_{\mathrm{in}}^{(\ell)})^\top\bigr),\; \onevec_n\,\bigr],
    \end{aligned}
    \label{eq:ols_flip}
    \end{equation}
    neutralizing the $-z$ affine jump of \eqref{eq:gelu_flip} in $<1\text{ ms}$. Fast cumulative rounds screen top candidates ranked by four black-box heuristics (post-OLS norm ratio, post-OLS validation MSE, $|b_{\mathrm{in},j}|$, and $|b_{\mathrm{in},j}|\norm{\mathbf{w}_{\mathrm{out},j}}_2$). In the fine residual regime ($\tau_{\mathrm{esc}} < \mathrm{va} < \tau_{\mathrm{exh}}$), \Cref{alg:signflip} removes all blind spots by exhaustively screening every one of the $L\dff$ neurons via cached $\mathbf{M}^{(\ell)}$ and short suffix L-BFGS before full-model verification of top candidates.
\end{enumerate}

\begin{algorithm}[!t]
\scriptsize
\caption{Per-Layer Lossless Surgical Twin+Fresh Re-Expansion (Cached Prefix)}
\label{alg:surgtf}
\KwIn{Exact model $\mathcal{M}$, layer order $\pi$, train subset $(\mathbf{X}_{\mathrm{sub}}, \mathbf{U}_{f,\mathrm{sub}})$, val $(\mathbf{X}_{\mathrm{va}}, \mathbf{U}_{f,\mathrm{va}})$}
\KwOut{Improved exact model $\mathcal{M}$ (monotonically non-increasing validation MSE)}
$\mathrm{va} \leftarrow \mathrm{MSE}(\mathcal{M}(\mathbf{X}_{\mathrm{va}}), \mathbf{U}_{f,\mathrm{va}})$\;
\For{$\ell \in \pi$}{
    \If{$\mathrm{va} \le \tau_{\mathrm{esc}}$}{\textbf{break}\;}
    Cache pre-FFN residual states $\mathbf{M}_{\mathrm{tr}}^{(\ell)}, \mathbf{M}_{\mathrm{va}}^{(\ell)}$ via layers $0..\ell-1$ + $\sfAttn_\ell$; snapshot suffix blocks $\ell..L-1$\;
    Merge self-dups ($\cos > \tau_{\mathrm{dup},f}$) in $\sfFFN_\ell$; construct $(2\dff + n_{\mathrm{fresh}})$-slot override = $[\text{existing } \dff] \parallel [-\text{twins } \dff] \parallel [\text{fresh } n_{\mathrm{fresh}}]$\;
    Set adaptive regularization factor $\rho \leftarrow \operatorname{clip}(\mathrm{va}/\mathrm{va}_0,\, \rho_{\min},\, 1.0)$\;
    Run local Adam (tunnel + Excess-$L_1$ condense; $\mathrm{lr}_{\mathrm{down}} = \alpha_{\mathrm{down}}\,\mathrm{lr}_{\mathrm{loc}}$) from cached $\mathbf{M}_{\mathrm{tr}}^{(\ell)}$ with penalties scaled by $\rho$\;
    Prune override back to $\dff$ slots; run suffix L-BFGS on $\sfFFN_\ell \cup \text{blocks}[\ell+1..L-1]$\;
    Evaluate $\mathrm{va}_{\mathrm{cand}}$ from cached $\mathbf{M}_{\mathrm{va}}^{(\ell)}$; \textbf{if} $\mathrm{va}_{\mathrm{cand}} < \eta_{\mathrm{surg}}\,\mathrm{va}$ \textbf{then} $\mathrm{va} \leftarrow \mathrm{va}_{\mathrm{cand}}$ \textbf{else} restore suffix snapshot\;
}
\If{any layer accepted}{Run short full-model FP32 L-BFGS (readout frozen)\;}
\Return $\mathcal{M}$\;
\end{algorithm}

\subsubsection{Step 6: Stage-4 Gauge-Locked \texttt{FP64} Polishing and Black-Box Restarts.}
Trapped attempts exceeding $\tau_{\mathrm{skip64}}$ bypass \texttt{FP64} optimization and immediately invoke a deterministic black-box restart ($s_{\mathrm{att}} = s_a + \delta_{\mathrm{seed}} r$). Otherwise, we apply strong-Wolfe L-BFGS~\cite{liu1989limited} in two decoupled phases:
\begin{enumerate}[leftmargin=1.5em,itemsep=1pt]
    \item \textbf{Stage 4a (Frozen-Readout $\mathbf{U}_f$ Polish):} Scaled \texttt{FP32} L-BFGS followed (if $\mathrm{va}_{\mathrm{fp32}} \le \tau_{\mathrm{post32}}$) by \texttt{FP64} L-BFGS on $\mathbf{U}_{f,\mathrm{tr}}$ with $(\mathbf{W}_U, \mathbf{b}_U)$ frozen, converging inner layers to the online noise floor with zero $O(\deff)$ gauge drift.
    \item \textbf{Stage 4b (Joint-$\mathbf{Z}$ \texttt{FP64} Polish):} Conditioned on $\mathrm{va}_{64} \le \tau_z$, unfreeze all parameters and run \texttt{FP64} L-BFGS directly on raw logits $\mathbf{Z}_{\mathrm{tr}}$ to eliminate Stage-1 ellipsoid radial bias. When inner convergence reaches $\tau_{\mathrm{full}}$ but internal validation P95 remains above the target floor, an exact microbatched L-BFGS pass accumulates full-$N_{\mathrm{tr}}$ gradients across all training sequences at constant GPU memory to damp inter-layer bias slow-mode variance.
    \item \textbf{Noise-Aware Low-Precision Stabilization:} Under sub-\texttt{FP32} oracles (\texttt{TF32}, \texttt{FP16}, or \texttt{BF16}), Stage~4 adds a precision-matched $L_2$ stabilizer $\lambda_{\mathrm{pol}}$ and reverts on internal validation degradation to prevent overfitting quantization noise.
\end{enumerate}

\subsection{Query and Computational Complexity}
\label{sec:complexity}

Let $|\theta_{\mathrm{id}}| = O\bigl((V + T_{\max})d + L(d^2 + d\dff)\bigr)$ denote the number of identifiable scalar degrees of freedom in $\theta_{\mathrm{eff}}$ (after quotienting out $\calG_{\mathrm{exact}}$).
\begin{itemize}[leftmargin=1.5em,itemsep=1pt]
    \item \textbf{Online Query Complexity:} Stage~0 issues a single non-adaptive batch of $N$ sequences ($N T_{\max}$ causal logit rows, $N T_{\max} V$ scalar logits). By \Cref{prop:stage1_readout}, Stage-1 algebraic readout recovery requires $M \ge D_q = \frac{\deff(\deff+1)}{2} + \deff + 1 = \Theta(d^2)$ distinct logit rows (oversampled under finite-precision noise). Across our 6-layer ($|\theta_{\mathrm{id}}| \approx 1.26\times 10^4$) and 12-layer ($|\theta_{\mathrm{id}}| \approx 2.08\times 10^4$) benchmarks, full recovery uses $N T_{\max} / |\theta_{\mathrm{id}}| \approx 7.8$ and $12.6$ causal logit positions per identifiable parameter, respectively.
    \item \textbf{Offline Stage-1 and Stage-2 Algebraic Complexity:} Economy SVD of $\mathbf{Z}_c \in \R^{M\times V}$ costs $O(MV\min(M,V))$ (or $O(MV\deff)$ with randomized SVD), while dense SVD of the quadric matrix $\mathbf{\Phi} \in \R^{M \times D_q}$ costs $O(M d^4)$ time and $O(M d^2)$ memory (reducible to $O(M d^2)$ per Lanczos iteration for large $d$). Stage-2 closed-form ridge regression solves a $(V + T_{\max})\times(V + T_{\max})$ linear system in $O\bigl((V+T_{\max})^3 + N T_{\max} d\bigr)$.
    \item \textbf{Offline Stage-3 and Stage-4 Optimization Complexity:} Stage~3A performs $S_{3A}$ overparameterized Adam steps of batch size $B_{3A}$ at cost $O\bigl(S_{3A} B_{3A} T_{\max} L(m_h d^2 + m_f d\dff)\bigr)$, plus at most $O(L^2 H)$ validation forward passes in $\sfOT$ (\Cref{alg:ot1d}). In Stages~3B and~3C, caching pre-FFN prefixes $\mathbf{M}^{(\ell)}$ halves the average forward/backward depth from $L$ to $L/2$; each closed-form OLS refit \eqref{eq:ols_flip} on $n$ cached tokens costs $O(n\dff^2 + \dff^3)$ ($<1\text{ ms}$), and exhaustive screening evaluates $O(L\dff)$ suffix passes per round. Finally, Stage-4 microbatched \texttt{FP64} L-BFGS evaluates $O\bigl(N_{\mathrm{tr}} T_{\max} L (d^2 + d\dff)\bigr)$ per full-dataset gradient step at constant $O(B_\mu)$ GPU memory.
\end{itemize}

\FloatBarrier
\section{Experimental Evaluation}
\label{sec:exp}

\subsection{Experimental Setup and Benchmark Configuration}
\label{sec:exp_setup}

All experiments run on a single NVIDIA GeForce RTX 3060~Ti GPU (Ampere, Compute Capability~8.6, 8~GB VRAM) with PyTorch~1.9.0+cu111, CUDA~11.1, and NumPy~1.26.4. Our benchmark suite uses Pre-LN GPT-2-style configurations with $V = 128$, $T_{\max} = 32$, $d = 16$ ($\deff = 15$), $H = 4$ ($\dhdim = 4$), $\dff = 16$, $\varepsilon_{\mathrm{LN}} = 10^{-5}$, exact $\sfGELU$, untied readout $(\mathbf{W}_U, \mathbf{b}_U)$, and depth $L \in \{1, 2, 3, 6, 12\}$. We choose untied readout to test the harder, full-gauge symmetry setting rather than tied embeddings ($\mathbf{W}_U = \mathbf{W}_E^\top$), and use $\dff = d = 16$ in our multi-layer sweeps to enable exhaustive multi-seed studies on a single GPU while separately testing FFN overcompleteness up to the standard GPT-2 ratio $\dff = 4d = 64$ in \Cref{sec:subfp32} (\Cref{fig:ffn_crb}a; scaling implications are discussed in \Cref{sec:conclusion}). Target weights follow GPT-2 depth-aware random initialization~\cite{radford2019language} with non-unit LayerNorm ($\boldsymbol{\gamma} \sim \mathrm{clip}(1+\mathcal{N}(0,0.15^2), 0.5, 1.5)$, $\boldsymbol{\beta} \sim \mathcal{N}(0,0.15^2)$, $\mathbf{W}_O, \mathbf{W}_{\mathrm{out}}$ scaled by $1/\sqrt{2L\cdot\text{fan\_in}}$, $\mathbf{b}_O, \mathbf{b}_{\mathrm{out}}$ scaled by $0.10/\sqrt{2L}$), maintaining controlled residual variance across depths; differences relative to language-model-trained checkpoints are discussed in \Cref{sec:conclusion}. Exact hyperparameters and frozen random seeds are tabulated in \Cref{app:hparams}.

For every experiment, an evaluation-only oracle (strictly separate from the adversary's query budget) generates four frozen unseen splits: \texttt{standard} (512 mixed-length sequences), \texttt{short} (256 sequences, $T\in[2,6]$), \texttt{long} (256 sequences, $T\in[24,32]$), and \texttt{small\_gap} (the 256 lowest top-1--top-2 logit-margin sequences selected from a 4,096-sequence pool). As an extra leakage-prevention and reproducibility safeguard on our primary 6-layer benchmark, we also run an independent replay check in which a fresh query set is serialized strictly as raw native-precision \texttt{(token\_ids, logits)} pairs to disk and recovered from scratch by a fresh solver instance with zero shared state.

\subsection{Native-Precision Numerical Audit}
\label{sec:audit}

\begin{figure}[t]
\centering
\includegraphics[width=\textwidth]{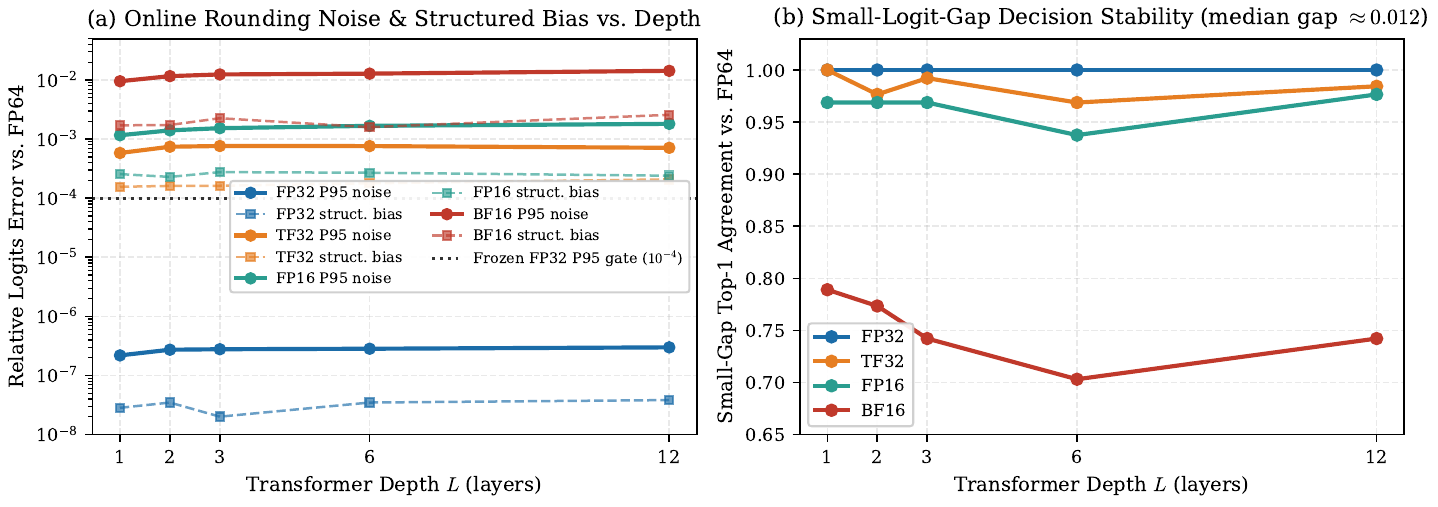}
\caption{Online precision audit across depths $L\in\{1,2,3,6,12\}$. (a)~Native rounding noise (P95) and non-vanishing structured bias vs.\ \texttt{FP64}; \texttt{FP32} stays $>300\times$ below the $10^{-4}$ threshold. (b)~Small-logit-gap Top-1 stability drops in \texttt{BF16} ($70\text{--}79\%$) while remaining $100\%$ in \texttt{FP32}.}
\label{fig:audit}
\end{figure}

Before evaluating extraction, we execute a hardware and numerical audit across all precision modes:
\begin{enumerate}[leftmargin=1.5em,itemsep=1pt]
    \item \textbf{Strict Native-Precision Execution:} Instrumenting all 171 tensor operations of a 12-layer forward pass confirms that every operator executes in its target dtype, producing finite outputs and strictly positive pairwise differences across all precision modes.
    \item \textbf{Ampere \texttt{TF32} Fallback Discovery and Mixed-Precision Kernels:} Probing cuBLAS with \texttt{allow\_tf32=True} revealed that matrix shape $32\times 16\times 64$ silently fell back to \texttt{FP32} ($\max|\Delta_{\text{hw}-\text{fp32}}| = 0.0$), whereas $1\times 16\times 16$, $64\times 16\times 128$, $512\times 16\times 64$, and $128\times 64\times 16$ triggered \texttt{TF32} matching our explicit RNA converter \eqref{eq:tf32_rna} within $9.5\times 10^{-6}$. Unconditional RNA rounding closes this loophole. Both \texttt{BF16} and \texttt{FP16} matmuls, LayerNorm, and softmax accumulate internally in \texttt{FP32} before casting back to 16-bit ($0.0$ max diff vs.\ \texttt{FP32}-then-cast reference).
    \item \textbf{Determinism:} Repeated identical-batch queries are bitwise exact ($0.0$ diff) across all four precisions, while batch-1 vs.\ batch-64 reduction-order differences remain $2.18\times 10^{-7}$ (\texttt{FP32}), $6.53\times 10^{-5}$ (\texttt{TF32}), $2.69\times 10^{-4}$ (\texttt{FP16}), and $0.0$ (\texttt{BF16}).
    \item \textbf{Noise, Structured Bias, and Frozen Thresholds:} \Cref{tab:audit} and \Cref{fig:audit} quantify online logits error relative to \texttt{FP64} across $L \in \{1,2,3,6,12\}$. Notably, \emph{structured mean rounding bias accounts for $11\%\text{--}46\%$ of total rounding RMS} across all precisions and depths---an irreducible floor that cannot be averaged away with more queries. Because native \texttt{FP32} noise at $L=12$ is $\mathrm{P95} = 2.99\times 10^{-7}$ ($\max = 4.02\times 10^{-7}$), more than two orders of magnitude below $10^{-4}$, we freeze uniform \texttt{FP32} acceptance gates: worst-block parameter error $\le 10^{-3}$, median block error $\le 10^{-4}$, unseen logits $\mathrm{P95} \le 10^{-4}$ and $\max \le 10^{-3}$ across all four splits, and $100\%$ head, neuron, and layer assignment accuracy.
\end{enumerate}

\begin{table}[t]
\centering
\caption{Online finite-precision noise, structured bias, bias-to-noise ratio, and small-logit-gap Top-1 agreement (vs.\ \texttt{FP64}) across depths $L \in \{1,3,6,12\}$.}
\label{tab:audit}
\setlength{\tabcolsep}{4.5pt}
\scriptsize
\resizebox{\textwidth}{!}{%
\begin{tabular}{@{}clcccccc@{}}
\toprule
Depth & Prec. & Rel.\ Median & Rel.\ P95 & Rel.\ Max & Struct.\ Bias & Bias/Noise & Small-Gap Top-1 \\
\midrule
\multirow{4}{*}{$L=1$}
 & \texttt{FP32} & $1.44\times 10^{-7}$ & $2.19\times 10^{-7}$ & $3.33\times 10^{-7}$ & $2.84\times 10^{-8}$ & $0.189$ & $1.0000$ \\
 & \texttt{TF32} & $4.20\times 10^{-4}$ & $5.83\times 10^{-4}$ & $1.05\times 10^{-3}$ & $1.56\times 10^{-4}$ & $0.382$ & $1.0000$ \\
 & \texttt{FP16} & $8.06\times 10^{-4}$ & $1.16\times 10^{-3}$ & $1.76\times 10^{-3}$ & $2.56\times 10^{-4}$ & $0.316$ & $0.9688$ \\
 & \texttt{BF16} & $6.32\times 10^{-3}$ & $9.55\times 10^{-3}$ & $1.28\times 10^{-2}$ & $1.71\times 10^{-3}$ & $0.265$ & $0.7891$ \\
\midrule
\multirow{4}{*}{$L=3$}
 & \texttt{FP32} & $1.71\times 10^{-7}$ & $2.78\times 10^{-7}$ & $5.01\times 10^{-7}$ & $2.01\times 10^{-8}$ & $0.109$ & $1.0000$ \\
 & \texttt{TF32} & $4.56\times 10^{-4}$ & $7.65\times 10^{-4}$ & $1.18\times 10^{-3}$ & $1.63\times 10^{-4}$ & $0.345$ & $0.9922$ \\
 & \texttt{FP16} & $9.40\times 10^{-4}$ & $1.53\times 10^{-3}$ & $2.54\times 10^{-3}$ & $2.77\times 10^{-4}$ & $0.282$ & $0.9688$ \\
 & \texttt{BF16} & $7.78\times 10^{-3}$ & $1.24\times 10^{-2}$ & $1.78\times 10^{-2}$ & $2.26\times 10^{-3}$ & $0.280$ & $0.7422$ \\
\midrule
\multirow{4}{*}{$L=6$}
 & \texttt{FP32} & $1.80\times 10^{-7}$ & $2.84\times 10^{-7}$ & $4.72\times 10^{-7}$ & $3.49\times 10^{-8}$ & $0.181$ & $1.0000$ \\
 & \texttt{TF32} & $4.58\times 10^{-4}$ & $7.63\times 10^{-4}$ & $1.32\times 10^{-3}$ & $1.79\times 10^{-4}$ & $0.376$ & $0.9688$ \\
 & \texttt{FP16} & $1.05\times 10^{-3}$ & $1.68\times 10^{-3}$ & $2.55\times 10^{-3}$ & $2.70\times 10^{-4}$ & $0.247$ & $0.9375$ \\
 & \texttt{BF16} & $7.92\times 10^{-3}$ & $1.28\times 10^{-2}$ & $2.00\times 10^{-2}$ & $1.59\times 10^{-3}$ & $0.186$ & $0.7031$ \\
\midrule
\multirow{4}{*}{$L=12$}
 & \texttt{FP32} & $1.90\times 10^{-7}$ & $2.99\times 10^{-7}$ & $4.02\times 10^{-7}$ & $3.84\times 10^{-8}$ & $0.193$ & $1.0000$ \\
 & \texttt{TF32} & $4.70\times 10^{-4}$ & $7.13\times 10^{-4}$ & $9.97\times 10^{-4}$ & $2.09\times 10^{-4}$ & $0.458$ & $0.9844$ \\
 & \texttt{FP16} & $1.12\times 10^{-3}$ & $1.81\times 10^{-3}$ & $3.35\times 10^{-3}$ & $2.41\times 10^{-4}$ & $0.203$ & $0.9766$ \\
 & \texttt{BF16} & $9.34\times 10^{-3}$ & $1.43\times 10^{-2}$ & $2.12\times 10^{-2}$ & $2.58\times 10^{-3}$ & $0.272$ & $0.7422$ \\
\bottomrule
\end{tabular}%
}
\end{table}

\subsection{Six-Layer Native \texttt{FP32} Extraction}
\label{sec:6L}

\begin{figure}[t]
\centering
\includegraphics[width=\textwidth]{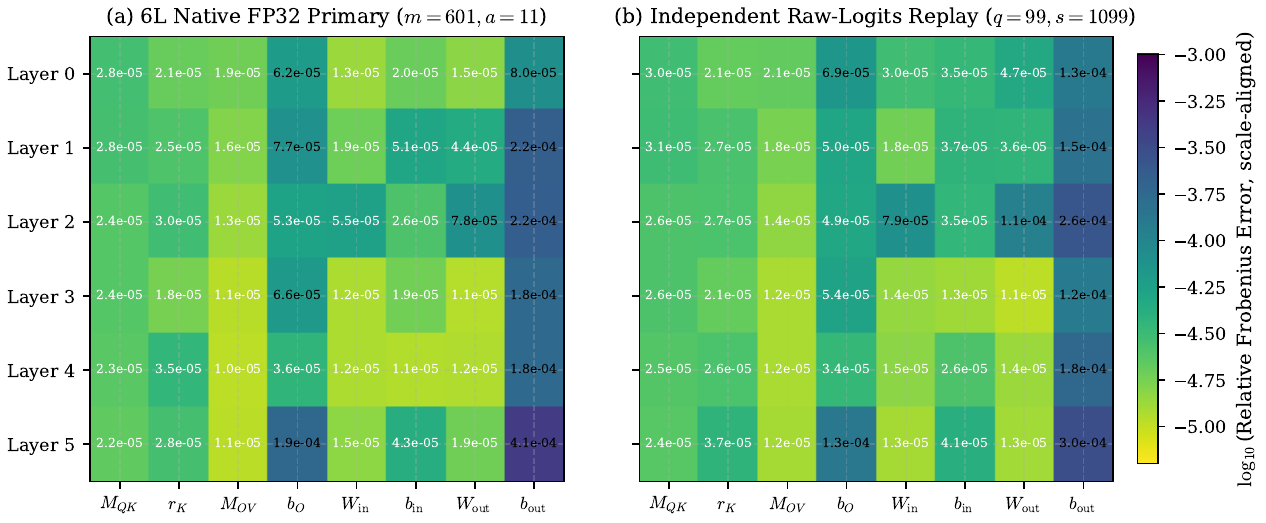}
\caption{Six-layer native \texttt{FP32} per-layer, per-module canonical parameter recovery error for (a)~the primary run and (b)~the independent replay sanity check. Every attention and FFN block across all 6 layers is recovered to $10^{-5}\text{--}10^{-4}$, with $\mathbf{b}_{\mathrm{out}}$ consistently exhibiting the highest error due to Jacobian conditioning (\Cref{sec:boundaries}).}
\label{fig:6L}
\end{figure}

On the 6-layer native \texttt{FP32} benchmark (52 canonical parameter blocks, 24 heads, 96 FFN neurons), our framework queries only $N=3{,}072$ unique sequences ($98{,}304$ causal logit positions, $48.0\text{ MB}$ raw \texttt{FP32} logits, $0.13\text{ s}$ online oracle time) and passes every frozen acceptance gate on Attempt~0 (zero restarts), with worst-block parameter error $4.14\times 10^{-4}$ ($\le 10^{-3}$), median error $2.35\times 10^{-5}$ ($\le 10^{-4}$), and unseen logits P95 of $6.58\text{--}7.43\times 10^{-6}$ (\Cref{tab:6L}, \Cref{fig:6L}). The independent raw-logits replay sanity check confirms consistent recovery without restarts ($2.96\times 10^{-4}$ worst-block error, $2.65\times 10^{-5}$ median error).

\begin{table}[t]
\centering
\caption{Six-layer native \texttt{FP32} full-parameter extraction results (primary run and independent raw-logits replay sanity check). Both succeed on Attempt~0 and satisfy every frozen worst-block, median, structural, and unseen-logits gate.}
\label{tab:6L}
\setlength{\tabcolsep}{4.5pt}
\scriptsize
\resizebox{\textwidth}{!}{%
\begin{tabular}{@{}lcccc@{}}
\toprule
Metric / Acceptance Gate & Frozen Gate & Primary Run ($m=601, a=11$) & Indep.\ Replay Check ($q=99$) & Pass? \\
\midrule
Unique Seqs / Tokens / Raw MB & --- & $3{,}072$ / $98{,}304$ / $48.0$ & $3{,}072$ / $98{,}304$ / $48.0$ & --- \\
Offline Solver Runtime (sec) & --- & $1{,}150.9\text{ s}$ (1 att.) & $1{,}340.6\text{ s}$ (1 att.) & --- \\
Stage-1 SVD Gap / Recon Err & --- & $1.82\times 10^{-7}$ / $7.51\times 10^{-8}$ & $1.81\times 10^{-7}$ / $7.52\times 10^{-8}$ & --- \\
Stage-4a FP64 $\mathbf{U}_f$ Val MSE & --- & $2.35\times 10^{-11}$ & $2.38\times 10^{-11}$ & --- \\
\midrule
Global Blocks ($\mathbf{W}_E / \mathbf{W}_P / \mathbf{W}_U / \mathbf{b}_U$) & $\le 10^{-3}$ & $7.7\text{e-}6 / 1.1\text{e-}5 / 9.8\text{e-}6 / 1.5\text{e-}5$ & $7.7\text{e-}6 / 1.1\text{e-}5 / 1.0\text{e-}5 / 1.5\text{e-}5$ & \checkmark \\
\textbf{Param Worst-Block Rel-Frob} (52 blks) & $\le 1.0\times 10^{-3}$ & $\mathbf{4.14\times 10^{-4}}$ (\texttt{L5.b\_out}) & $\mathbf{2.96\times 10^{-4}}$ (\texttt{L5.b\_out}) & \checkmark \\
\textbf{Param Median Rel-Frob} & $\le 1.0\times 10^{-4}$ & $\mathbf{2.35\times 10^{-5}}$ & $\mathbf{2.65\times 10^{-5}}$ & \checkmark \\
Param P95 Rel-Frob & --- & $1.99\times 10^{-4}$ & $1.75\times 10^{-4}$ & --- \\
Head / Neuron Coverage (tol $10^{-2}$) & $= 1.00$ & $\mathbf{1.00}$ (24/24) / $\mathbf{1.00}$ (96/96) & $\mathbf{1.00}$ (24/24) / $\mathbf{1.00}$ (96/96) & \checkmark \\
Layer Assignment Accuracy & $= 1.00$ & $\mathbf{1.00}$ (6/6, diag-best $6/6$) & $\mathbf{1.00}$ (6/6, diag-best $6/6$) & \checkmark \\
Raw Global Scale $s^\star$ ($|s^\star - 1|$) & reported & $0.5209$ ($0.479$) & $0.5209$ ($0.479$) & info \\
\midrule
Unseen \texttt{standard} P95 / Max & $\le 10^{-4} / 10^{-3}$ & $7.43\times 10^{-6}$ / $2.24\times 10^{-5}$ & $7.88\times 10^{-6}$ / $1.79\times 10^{-5}$ & \checkmark \\
Unseen \texttt{short} ($T\in[2,6]$) P95 / Max & $\le 10^{-4} / 10^{-3}$ & $6.98\times 10^{-6}$ / $3.05\times 10^{-5}$ & $7.19\times 10^{-6}$ / $3.52\times 10^{-5}$ & \checkmark \\
Unseen \texttt{long} ($T\in[24,32]$) P95 / Max & $\le 10^{-4} / 10^{-3}$ & $6.58\times 10^{-6}$ / $1.16\times 10^{-5}$ & $7.05\times 10^{-6}$ / $1.19\times 10^{-5}$ & \checkmark \\
Unseen \texttt{small\_gap} P95 / Max & $\le 10^{-4} / 10^{-3}$ & $6.65\times 10^{-6}$ / $1.32\times 10^{-5}$ & $7.41\times 10^{-6}$ / $1.33\times 10^{-5}$ & \checkmark \\
Unseen \texttt{small\_gap} Top-1 Agree & --- & $\mathbf{1.0000}$ (med gap $0.0115$) & $\mathbf{1.0000}$ (med gap $0.0115$) & \checkmark \\
\bottomrule
\end{tabular}%
}
\end{table}

The internal convergence trajectory directly validates each stage: Stage~3A reached $\mathrm{va} = 1.37\times 10^{-4}$; two Stage~3B global Twin+Fresh rounds lowered $\mathrm{va}$ to $1.15\times 10^{-4}$; three OLS-compensated sign flips (\texttt{L4:n10}, \texttt{L5:n15}, \texttt{L5:n12}) dropped $\mathrm{va}$ by $34\times$ to $3.35\times 10^{-6}$; a Cycle-2 re-expansion broke the last neuron trap to $4.98\times 10^{-7}$; and Stage~4a \texttt{FP64} $\mathbf{U}_f$ L-BFGS reached $2.35\times 10^{-11}$. Confirming \Cref{thm:scale}, raw scale $s^\star = 0.5209$ drifted freely without degrading unseen logits ($\mathrm{P95} = 7.43\times 10^{-6}$), while every scale-aligned canonical block matched ground truth within $4.14\times 10^{-4}$.

\subsection{Twelve-Layer Algorithmic Ablation, Multi-Seed Suite, and \texttt{FP64} Control}
\label{sec:12L}

\begin{figure}[t]
\centering
\includegraphics[width=\textwidth]{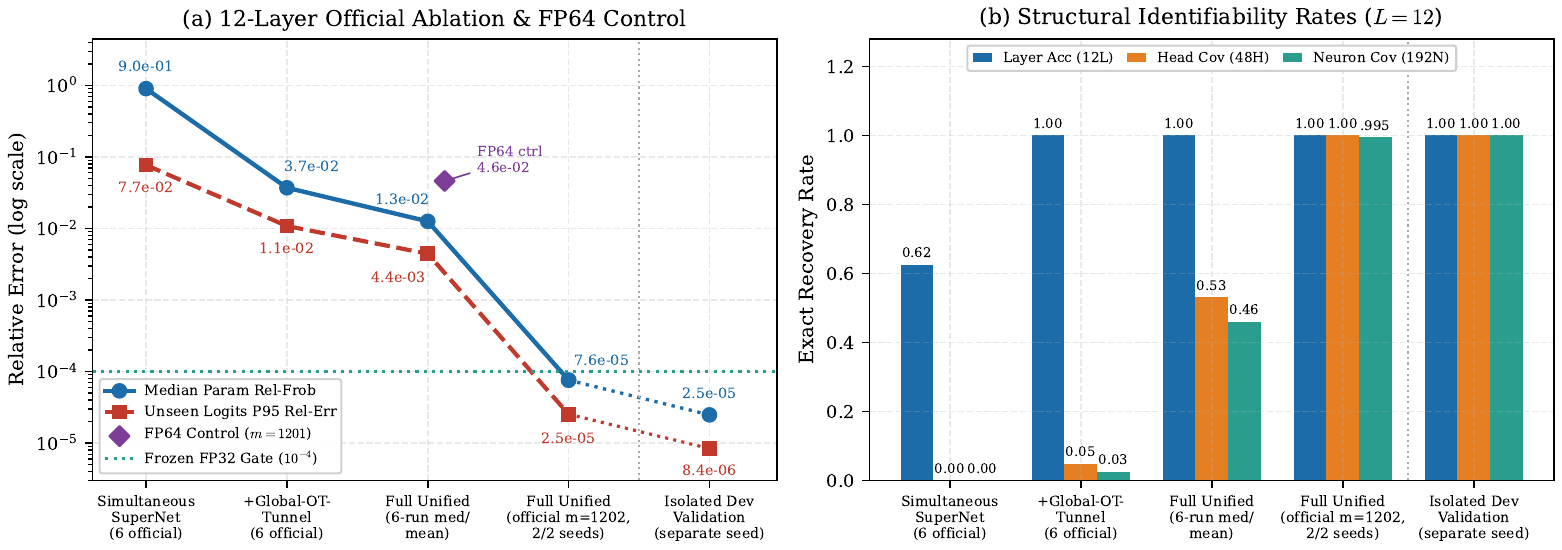}
\caption{Twelve-layer official ablation, structural recovery, and \texttt{FP64} control. (a)~Median parameter and unseen logits error across official 6-run configurations, official target $m=1202$ ($2/2$ seeds), the \texttt{FP64} control on $m=1201$ (purple diamond), and isolated development validation. (b)~Exact layer, head, and neuron recovery rates: depth transport achieves $\mathrm{LAcc}=1.00$ across all $8/8$ runs, while adding Surgical Twin+Fresh lifts official mean head/neuron coverage $11\text{--}18\times$ and reaches $48/48$ heads and $191/192$ neurons on $m=1202$.}
\label{fig:12L_prog}
\end{figure}

Doubling depth to $L=12$ layers (100 canonical parameter blocks, 48 heads, 192 neurons; $N=8{,}192$ unique sequences, $262{,}144$ causal positions, $128\text{ MB}$ raw logits, $0.45\text{ s}$ online oracle time) stress-tests our framework against the depth-induced commutativity and coupled FFN sign-flip obstructions analyzed in \Cref{sec:insights}. To prevent overfitting solver hyperparameters to test targets, we evaluate a strictly held-out multi-seed evaluation suite (referred to as the \emph{official} benchmark in \Cref{fig:12L_prog}; 25.8 GPU-hours total across 8 runs: 3 held-out target models $m\in\{1201,1202,1203\}\times 2$ attack seeds $a\in\{11,22\}$ in native \texttt{FP32}, an independent raw-logits replay on $m=1201$, and an idealized \texttt{FP64} oracle control on $m=1201, a=11$ under the identical 2-attempt budget), reported separately from the single development target used during solver design (\emph{isolated dev validation}). \Cref{tab:12L} and \Cref{fig:12L_prog} present the stepwise algorithmic ablation, while \Cref{tab:12L_perrun} gives the per-run held-out breakdown.

\begin{table}[t]
\centering
\caption{Twelve-layer stepwise algorithmic ablation across untouched official seeds ($3\times 2 = 6$ native \texttt{FP32} runs), the best official target ($m=1202$, $2/2$ attack seeds), the idealized \texttt{FP64} oracle control ($m=1201$), and isolated development validation. Multi-run rows report mean LAcc/HCov/NCov and median-of-6 parameter/logits errors.}
\label{tab:12L}
\setlength{\tabcolsep}{3.3pt}
\scriptsize
\resizebox{\textwidth}{!}{%
\begin{tabular}{@{}lccccccc@{}}
\toprule
Solver Configuration & Evaluation Set & LAcc & HCov & NCov & Param Med & Param Worst & Std Logits P95 \\
\midrule
\textbf{Simultaneous SuperNet} (baseline) & Official $6$ runs & $0.625$ & $0.000$ & $0.000$ & $9.03\times 10^{-1}$ & $4.62\times 10^{0}$ & $7.72\times 10^{-2}$ \\
\textbf{+Global-OT-Tunnel} (depth transport) & Official $6$ runs & $\mathbf{1.000}$ & $0.049$ & $0.026$ & $3.71\times 10^{-2}$ & $1.36\times 10^{0}$ & $1.08\times 10^{-2}$ \\
\textbf{Full Unified} (+SurgTF + Exh.\ SF + Full-$\mathbf{Z}$) & Official $6$ runs (agg.) & $\mathbf{1.000}$ & $0.531$ & $0.460$ & $1.26\times 10^{-2}$ & $6.09\times 10^{-1}$ & $4.44\times 10^{-3}$ \\
\quad $\hookrightarrow$ Official target $m=1202$ & $2/2$ attack seeds & $\mathbf{1.000}$ & $\mathbf{1.000}$ & $0.995$ & $\mathbf{7.59\times 10^{-5}}$ & $3.91\times 10^{-2\,*}$ & $\mathbf{2.53\times 10^{-5}}$ \\
\quad $\hookrightarrow$ \texttt{FP64} oracle control & $m=1201, a=11$ & $\mathbf{1.000}$ & $0.000$ & $0.000$ & $4.62\times 10^{-2}$ & $2.36\times 10^{0}$ & $9.98\times 10^{-3}$ \\
\midrule
\textbf{+Lossless Surgical-TF} & Isolated dev seed & $\mathbf{1.000}$ & $\mathbf{1.000}$ & $\mathbf{1.000}$ & $\mathbf{2.48\times 10^{-5}}$ & $3.62\times 10^{-3\,\dagger}$ & $\mathbf{7.8\text{--}8.9\times 10^{-6}}$ \\
\bottomrule
\end{tabular}%
}
\par\vspace{2pt}\noindent\parbox{\textwidth}{\tiny $^*$On both attack seeds of official target $m=1202$, 11/13 frozen gates pass (all 48/48 heads, 191/192 neurons, 89--90/100 blocks $\le 10^{-3}$, and all 8/8 unseen logits gates with $100\%$ small-gap Top-1); only a single low-curvature Layer-8 neuron (\texttt{L8.b\_in} $= 3.9\times 10^{-2}$) remains unflipped at $\mathrm{va} \approx 7\times 10^{-10}$. $^\dagger$On the isolated dev seed, 12/13 gates pass (P95 param $3.25\times 10^{-4}$, $100\%$ small-gap Top-1); only single bias \texttt{L10.b\_out} $=3.62\times 10^{-3}$ reflected 2,048-sequence subset variance.}
\end{table}

\begin{table}[t]
\centering
\caption{Complete per-run breakdown of the official 12-layer suite ($N=8{,}192$, 2-attempt budget): 6 native \texttt{FP32} runs ($m\in\{1201,1202,1203\}\times a\in\{11,22\}$), independent raw-logits replay, and the direct idealized \texttt{FP64} oracle control.}
\label{tab:12L_perrun}
\setlength{\tabcolsep}{3.0pt}
\scriptsize
\resizebox{\textwidth}{!}{%
\begin{tabular}{@{}lcccccccccc@{}}
\toprule
Run (Seed / Oracle) & $\mathbf{W}_U$ Err & LAcc & HCov & NCov & Param Med & Param Worst (Blk) & Std P95 & SG Top-1 & Stage-4a $\mathbf{U}_f$ & Gates \\
\midrule
$m=1201, a=11$ (\texttt{FP32}) & $1.35\text{e-}5$ & $1.00$ & $27/48$ & $88/192$ & $1.01\text{e-}2$ & $4.02\text{e-}1$ (\texttt{L7.W\_out}) & $3.60\text{e-}3$ & $0.953$ & $5.00\text{e-}6$ & $1/13$ \\
$m=1201, a=22$ (\texttt{FP32}) & $1.33\text{e-}5$ & $1.00$ & $10/48$ & $21/192$ & $2.24\text{e-}2$ & $7.39\text{e+}0$ (\texttt{L5.b\_out}) & $6.55\text{e-}3$ & $0.910$ & $1.53\text{e-}5$ & $1/13$ \\
$m=1202, a=11$ (\texttt{FP32}) & $1.18\text{e-}5$ & $1.00$ & $\mathbf{48/48}$ & $\mathbf{191/192}$ & $\mathbf{7.76\text{e-}5}$ & $3.92\text{e-}2$ (\texttt{L8.b\_in}) & $\mathbf{2.49\text{e-}5}$ & $\mathbf{1.000}$ & $7.68\text{e-}10$ & $\mathbf{11/13}$ \\
$m=1202, a=22$ (\texttt{FP32}) & $1.16\text{e-}5$ & $1.00$ & $\mathbf{48/48}$ & $\mathbf{191/192}$ & $\mathbf{7.42\text{e-}5}$ & $3.90\text{e-}2$ (\texttt{L8.b\_in}) & $\mathbf{2.57\text{e-}5}$ & $\mathbf{1.000}$ & $6.43\text{e-}10$ & $\mathbf{11/13}$ \\
$m=1203, a=11$ (\texttt{FP32}) & $1.59\text{e-}5$ & $1.00$ & $0/48$ & $0/192$ & $5.43\text{e-}2$ & $4.80\text{e+}0$ (\texttt{L10.b\_out}) & $1.06\text{e-}2$ & $0.910$ & $3.56\text{e-}5$ & $1/13$ \\
$m=1203, a=22$ (\texttt{FP32}) & $1.53\text{e-}5$ & $1.00$ & $20/48$ & $39/192$ & $1.51\text{e-}2$ & $8.16\text{e-}1$ (\texttt{L10.b\_out}) & $5.28\text{e-}3$ & $0.980$ & $8.88\text{e-}6$ & $1/13$ \\
\midrule
$m=1201, q=99$ (Replay) & $1.31\text{e-}5$ & $1.00$ & $31/48$ & $109/192$ & $8.39\text{e-}3$ & $7.28\text{e-}1$ (\texttt{L8.b\_out}) & $3.67\text{e-}3$ & $0.957$ & $4.54\text{e-}6$ & $1/13$ \\
$m=1201, a=11$ (\texttt{FP64} ctrl) & $1.35\text{e-}5$ & $1.00$ & $0/48$ & $0/192$ & $4.62\text{e-}2$ & $2.36\text{e+}0$ (\texttt{L5.b\_out}) & $9.98\text{e-}3$ & $0.867$ & $3.86\text{e-}5$ & $1/13$ \\
\bottomrule
\end{tabular}%
}
\end{table}

The 12-layer evaluation yields four findings:
\begin{enumerate}[leftmargin=1.5em,itemsep=1pt]
    \item \emph{Consistent Readout and Depth-Order Resolution ($8/8$ runs):} Across every official \texttt{FP32} run, replay, and \texttt{FP64} control, Stage-1 ellipsoid recovery extracts $\mathbf{W}_U$ to $1.16\text{--}1.59\times 10^{-5}$, and Global-$(LH)$ + 1D-OT + Neighbor-Clone Tunneling locks layer-assignment accuracy to $\mathbf{1.000}$ ($12/12$ layers, $100\%$ diagonal-best) on all $8/8$ runs---up from $0.33\text{--}0.83$ under simultaneous super-network peeling, eliminating depth scrambling.
    \item \emph{Multi-Seed Gains and Near-Complete Official Extraction on $m=1202$:} Adding Lossless Per-Layer Surgical Twin+Fresh, exhaustive suffix-cached sign-flip screening, and full-dataset Joint-$\mathbf{Z}$ raises mean official head coverage $10.8\times$ ($0.049 \to 0.531$) and neuron coverage $17.7\times$ ($0.026 \to 0.460$). On untouched target $m=1202$, \emph{both} independent attack seeds ($a=11$ and $a=22$) converge to Stage-4a $\mathbf{U}_f$ MSE $= 6.43\text{--}7.68\times 10^{-10}$, recovering all $12/12$ layers, all $48/48$ attention heads ($\mathbf{M}_{QK}, \mathbf{M}_{OV} \in [2.3, 8.2]\times 10^{-5}$), $191/192$ FFN neurons ($99.48\%$), global embeddings ($\mathbf{W}_E, \mathbf{W}_P \approx 2.0\text{--}2.3\times 10^{-5}$), median parameter error $7.42\text{--}7.76\times 10^{-5}$ ($\le 10^{-4}$ gate), and passing all $8/8$ unseen logits gates ($\mathrm{P95} = 2.06\text{--}2.57\times 10^{-5}$, $100.0\%$ small-gap Top-1) for $11/13$ frozen gates overall (alongside $12/13$ gates, $48/48$ heads, $192/192$ neurons, and $2.48\times 10^{-5}$ median error on isolated development validation).
    \item \emph{Low-Curvature Near-Symmetric GELU Neuron Pathology:} Both independent attack seeds on $m=1202$ missed the \emph{same} single neuron in Layer~8 (\texttt{L8.b\_in} $= 3.92\times 10^{-2}$ vs.\ $3.90\times 10^{-2}$, worst unit error $0.1419$ vs.\ $0.1405$). Inspecting $m=1202$'s Layer-8 weights reveals a neuron with small input norm ($\norm{\mathbf{w}_{\mathrm{in}}}_2 = 0.453$, second-smallest norm product among all 192 neurons) and near-zero bias ($b_{\mathrm{in}} = +0.060$): its sign-flipped basin sits at $\mathrm{va} \approx 7\times 10^{-10}$, over three orders of magnitude below the escape trigger $\tau_{\mathrm{esc}} = 1.5\times 10^{-6}$, yet prevents clearing the $10^{-3}$ worst-block gate.
    \item \emph{Depth-Induced Non-Convex Optimization Barrier Isolated by the \texttt{FP64} Control:} Across all 6 official \texttt{FP32} runs under a 2-attempt budget ($R_{\max}=1$, $\sim 3.1\text{ h}$/run), $0/6$ runs pass all $13/13$ gates: on $m=1201$ and $m=1203$ (and replay), Stage-3B/3C reduces validation MSE by $20\text{--}50\times$ (to $4.5\times 10^{-6}\text{--}3.6\times 10^{-5}$, recovering up to $31/48$ heads and $109/192$ neurons), but coupled mid-layer FFN traps in layers~5--10 prevent reaching the sub-$10^{-6}$ Stage-4b basin. The \emph{idealized \texttt{FP64} oracle control} on $m=1201, a=11$ stalls in the same mid-layer regime ($\mathrm{LAcc}=1.00$, Stage-4a $\mathbf{U}_f = 3.86\times 10^{-5}$, $\mathrm{med} = 4.62\times 10^{-2}$, worst \texttt{L5.b\_out} $= 2.36$). This separates precision from depth: the residual 12-layer success-rate ceiling is a \emph{non-convex depth-optimization barrier}, not a native \texttt{FP32} rounding limitation.
\end{enumerate}

\subsection{Sub-\texttt{FP32} Module Boundaries and Ablations}
\label{sec:subfp32}

Applying our unified solver with precision-calibrated noise stabilization isolates true finite-precision recoverability across \texttt{FP32}, \texttt{TF32}, \texttt{FP16}, and \texttt{BF16} at $L=1$ ($N=1{,}024$) and $L=3$ ($N=2{,}048$). For uniform cross-precision comparison across all 16 runs in \Cref{tab:subfp32}, this sweep uses a lighter solver budget ($m_h=2$, single escape cycle, 3,800 super-network steps); under this reduced budget, one $L=3$ \texttt{FP32} seed ($m=402$) stalls in a local trap that resolves under the full budget ($m_h=3$, 2 cycles), whereas \texttt{TF32} and \texttt{FP16} converge on both seeds.

\begin{table}[t]
\centering
\caption{Sub-\texttt{FP32} module-wise recovery across precisions at $L=1$ and $L=3$ (evaluated against online quantized target weights $\theta_{\calP}$, plus median error vs.\ pre-quantization \texttt{FP64} weights $\theta$). Each cell reports both seeds ($m=401 / 402$).}
\label{tab:subfp32}
\setlength{\tabcolsep}{3.5pt}
\scriptsize
\resizebox{\textwidth}{!}{%
\begin{tabular}{@{}clcccccc@{}}
\toprule
Depth & Prec. & Param Med (vsQ) & Param Worst (vsQ) & Med (vs64) & HCov / NCov & Online Logit P95 & SG Top-1 \\
\midrule
\multirow{4}{*}{$L=1$}
 & \texttt{FP32} & $3.06\text{e-}5\,/\,2.36\text{e-}5$ & $1.52\text{e-}4\,/\,7.05\text{e-}5$ & $3.1\text{e-}5\,/\,2.4\text{e-}5$ & $1.00/1.00$ & $1.10\text{e-}5\,/\,8.04\text{e-}6$ & $.996/1.00$ \\
 & \texttt{TF32} & $3.26\text{e-}4\,/\,2.77\text{e-}4$ & $9.97\text{e-}4\,/\,7.40\text{e-}4$ & $3.3\text{e-}4\,/\,2.8\text{e-}4$ & $1.00/1.00$ & $4.89\text{e-}4\,/\,4.89\text{e-}4$ & $.988/.984$ \\
 & \texttt{FP16} & $3.73\text{e-}4\,/\,4.44\text{e-}4$ & $1.63\text{e-}3\,/\,1.75\text{e-}3$ & $5.1\text{e-}4\,/\,6.1\text{e-}4$ & $1.00/1.00$ & $9.98\text{e-}4\,/\,9.45\text{e-}4$ & $.973/.961$ \\
 & \texttt{BF16} & $1.01\text{e-}2\,/\,3.71\text{e-}3$ & $6.90\text{e+}0\,/\,1.64\text{e-}2$ & $1.0\text{e-}2\,/\,4.3\text{e-}3$ & $1.00/.88\text{--}1.0$ & $1.12\text{e-}2\,/\,7.42\text{e-}3$ & $.789/.801$ \\
\midrule
\multirow{4}{*}{$L=3$}
 & \texttt{FP32}$^\dagger$ & $3.04\text{e-}5\,/\,3.45\text{e-}2$ & $6.35\text{e-}4\,/\,1.16\text{e+}1$ & $3.0\text{e-}5\,/\,3.4\text{e-}2$ & $1.0/.67,\,1.0/.58$ & $6.09\text{e-}6\,/\,2.22\text{e-}2$ & $1.00/.785$ \\
 & \texttt{TF32} & $3.71\text{e-}4\,/\,4.10\text{e-}4$ & $2.42\text{e-}3\,/\,1.97\text{e-}3$ & $3.7\text{e-}4\,/\,4.1\text{e-}4$ & $1.00/1.00$ & $5.55\text{e-}4\,/\,5.48\text{e-}4$ & $.980/.988$ \\
 & \texttt{FP16} & $6.62\text{e-}4\,/\,9.27\text{e-}4$ & $5.12\text{e-}3\,/\,6.77\text{e-}3$ & $7.6\text{e-}4\,/\,9.8\text{e-}4$ & $1.00/1.00$ & $1.25\text{e-}3\,/\,1.21\text{e-}3$ & $.965/.977$ \\
 & \texttt{BF16} & $5.63\text{e-}3\,/\,1.04\text{e-}2$ & $4.31\text{e-}2\,/\,2.34\text{e+}0$ & $6.5\text{e-}3\,/\,1.0\text{e-}2$ & $1.00/.98\text{--}1.0$ & $1.01\text{e-}2\,/\,1.02\text{e-}2$ & $.762/.762$ \\
\bottomrule
\end{tabular}%
}
\par\vspace{2pt}\noindent\parbox{\textwidth}{\tiny $^\dagger$Under the reduced low-precision sweep budget ($m_h=2$, single escape cycle, 3,800 super-network steps), $L=3$ \texttt{FP32} $m=402$ hit one local trap (resolved by the full $m_h=3$, 2-cycle budget), whereas \texttt{TF32} and \texttt{FP16} converged on both seeds.}
\end{table}

\begin{figure}[t]
\centering
\includegraphics[width=\textwidth]{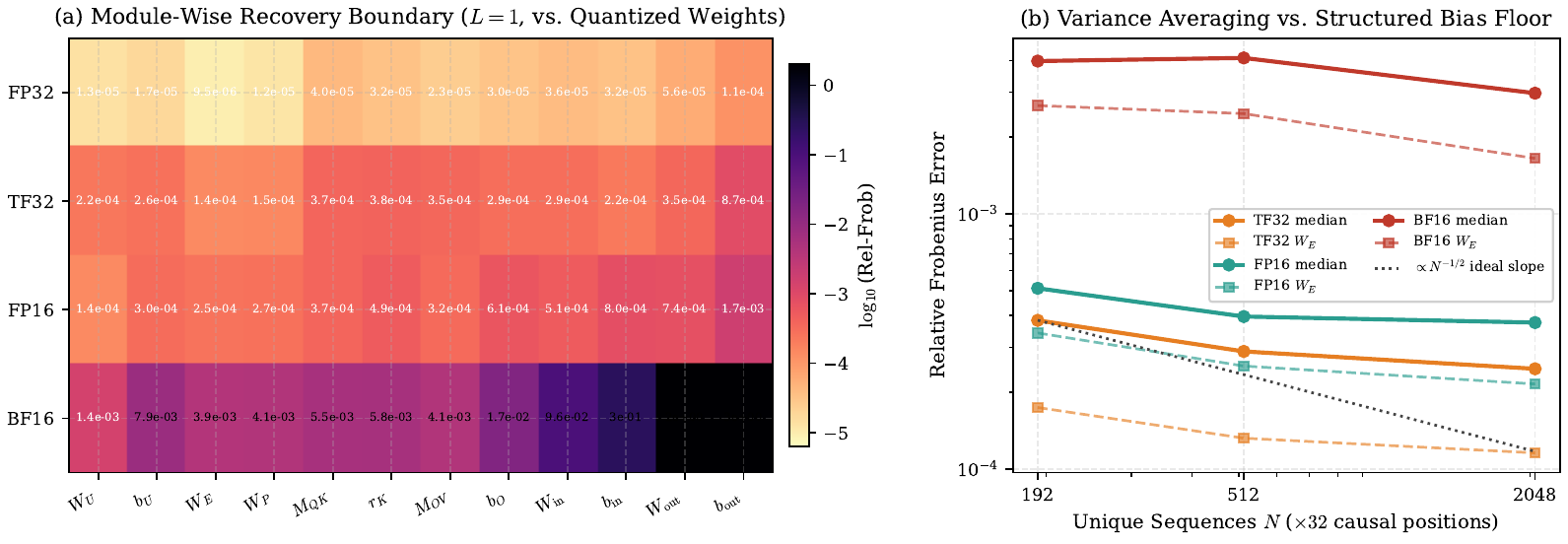}
\caption{Sub-\texttt{FP32} recoverability boundaries. (a)~Module-wise recovery heatmap ($L=1$, median over seeds): \texttt{TF32} and \texttt{FP16} recover all blocks to $10^{-4}\text{--}10^{-3}$, whereas \texttt{BF16} exhibits FFN degradation. (b)~Probe-redesign scaling ($N=192\to 512\to 2{,}048$): error improves slower than $N^{-1/2}$ as it saturates at the structured rounding bias floor.}
\label{fig:subfp32}
\end{figure}

\begin{figure}[t]
\centering
\includegraphics[width=\textwidth]{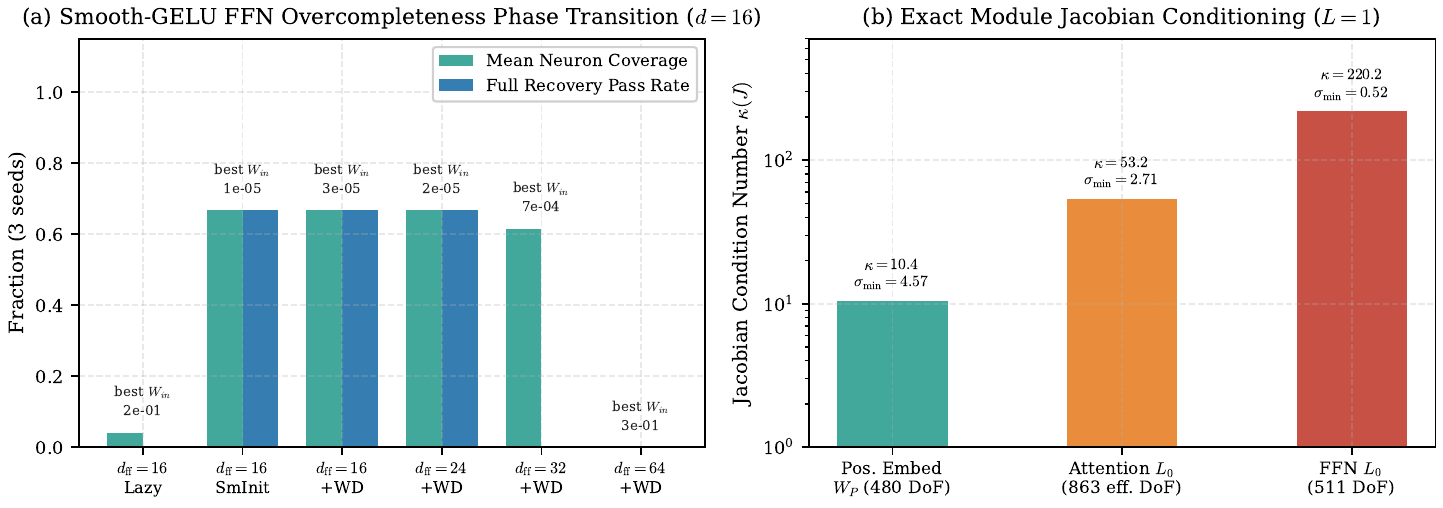}
\caption{(a)~Smooth-GELU FFN width ablation ($d=16$, 3 seeds each): lazy init fails ($0/3$), small-init succeeds at $\dff\in\{16,24\}$, and overcompleteness triggers exact-width collapse at $\dff\in\{32,64\}$. (b)~Exact module Jacobian Cram\'er--Rao condition numbers ($L=1$): $\kappa(\mathrm{FFN}) = 220.2 \gg \kappa(\mathrm{Attn}) = 53.2 \gg \kappa(\mathbf{W}_P) = 10.4$.}
\label{fig:ffn_crb}
\end{figure}

\paragraph{Separating Remediable Failures from Irreducible Floors.}\nopagebreak
\begin{itemize}[leftmargin=1.4em,itemsep=2pt]
    \item \textbf{Module Hierarchy (\Cref{tab:subfp32}, \Cref{fig:subfp32}a):} Across every precision, global embeddings $(\mathbf{W}_E, \mathbf{W}_P)$ and readout $\mathbf{W}_U$ are recovered most accurately (\texttt{TF32}: $1.3\text{--}2.3\times 10^{-4}$), followed by attention invariants $(\mathbf{M}_{QK}, \mathbf{M}_{OV})$ ($3.3\text{--}3.8\times 10^{-4}$), whereas FFN $(\mathbf{W}_{\mathrm{out}}, \mathbf{b}_{\mathrm{out}})$ is systematically $3\text{--}5\times$ worse and the first block to blow up in \texttt{BF16} ($\mathbf{b}_{\mathrm{out}} = 6.90$ at $L=1$ $m=401$, $\mathbf{W}_{\mathrm{out}} = 2.34$ at $L=3$ $m=402$). Moreover, in \texttt{FP16} our recovered weights match \emph{online quantized weights} $\theta_{\calP}$ closer than pre-quantization \texttt{FP64} weights ($3.73\times 10^{-4}$ vs.\ $5.14\times 10^{-4}$), reflecting the $\sim 3\times 10^{-4}$ quantization-cell floor.
    \item \textbf{Probe Redesign (\Cref{fig:subfp32}b):} Scaling structured probes from $N=192$ ($6{,}144$ positions) to $N=2{,}048$ ($65{,}536$ positions, $10.7\times$ data) lowers median error in \texttt{TF32} ($3.83\times 10^{-4} \to 2.47\times 10^{-4}$, worst $2.26\times 10^{-3}\to 9.33\times 10^{-4}$), \texttt{FP16} ($5.11\times 10^{-4} \to 3.75\times 10^{-4}$), and \texttt{BF16} ($3.97\times 10^{-3}\to 2.97\times 10^{-3}$). Improvement is slower than the ideal $1/\sqrt{10.7} \approx 3.3\times$ variance slope because estimation saturates at the \emph{structured bias floor} (\Cref{tab:audit}).
    \item \textbf{Naive vs.\ Unified Solver Ablation:} Comparing a naive exact-width unregularized solver against our Super-Network + Noise-Aware solver on $L=1$ ($m=406$) demonstrates a contrast in \texttt{FP16}: naive exact-width fitting fails ($\mathrm{med}=8.99\times 10^{-2}$, $\mathrm{worst}=8.07\times 10^{-1}$, $\mathrm{HCov}=0.00$, $\mathrm{NCov}=0.00$), whereas our solver achieves $\mathrm{med}=4.56\times 10^{-4}$, $\mathrm{worst}=1.20\times 10^{-3}$, and $\mathbf{100\%}$ head and neuron coverage---a $200\times$ error reduction from solver redesign.
    \item \textbf{FFN Overcompleteness Phase Transition (\Cref{fig:ffn_crb}a):} Isolating the smooth-GELU FFN block across $\dff \in \{16, 24, 32, 64\}$ at $d=16$ confirms two phenomena: (i)~at $\dff=16$, standard lazy initialization ($\sigma=0.25$) yields $0/3$ full recoveries (mean neuron coverage $4\%$), whereas small initialization ($\sigma=0.05$) jumps to $2/3$ ($\mathbf{W}_{\mathrm{in}} = 1.4\times 10^{-5}$); (ii)~once $\dff \ge 2d = 32$, exact-width optimization drops back to $0/3$ full recoveries ($0\%$ coverage at $\dff=64$), validating slot overparameterization and Excess-$L_1$ peeling.
\end{itemize}

\section{Finite-Precision Recoverability Boundaries}
\label{sec:boundaries}

Independent of solver strength, we separate finite-precision recoverability limits into two classes (\Cref{tab:boundaries}): formal information-theoretic and floating-point indistinguishability results (\Cref{sec:bound_formal}) and numerical dynamic-range and Jacobian conditioning limits (\Cref{sec:bound_numeric}).

\begin{table}[t]
\centering
\caption{Finite-precision recoverability boundaries: quantization-cell collision indistinguishability, softmax underflow erasure ($\Delta\alpha$ for a $0.5$ score shift), and \texttt{FP16} dynamic-range overflow cliff ($L=6$).}
\label{tab:boundaries}
\setlength{\tabcolsep}{4pt}
\scriptsize
\resizebox{\textwidth}{!}{%
\begin{tabular}{@{}lccccccc@{}}
\toprule
Precision & Theory RMS & \multicolumn{2}{c}{Quant.\ Collision ($\mathbf{W}_U$)} & \multicolumn{2}{c}{Softmax $\Delta\alpha$ (Gap $14$ / $18$)} & \multicolumn{2}{c}{Overflow Cliff ($25\times$ / $100\times$)} \\
\cmidrule(lr){3-4}\cmidrule(lr){5-6}\cmidrule(lr){7-8}
 & $u/\sqrt{12}$ & FP64 $\Delta \mathbf{W}_U$ & Online $\Delta \mathbf{Z}$ & Gap $=14$ & Gap $=18$ & Finite? & \texttt{NaN} frac \\
\midrule
\texttt{FP32} & $3.44\times 10^{-8}$ & $7.33\times 10^{-8}$ & $\mathbf{0.0}$ (indist.) & $3.58\times 10^{-7}$ & $5.99\times 10^{-9}$ & Yes / Yes & $0.0$ / $0.0$ \\
\texttt{TF32} & $2.82\times 10^{-4}$ & $6.00\times 10^{-4}$ & $4.50\times 10^{-3\,*}$ & --- & --- & Yes / Yes & $0.0$ / $0.0$ \\
\texttt{FP16} & $2.82\times 10^{-4}$ & $6.00\times 10^{-4}$ & $\mathbf{0.0}$ (indist.) & $3.58\times 10^{-7}$ & $\mathbf{0.0}$ (\textbf{erased}) & Yes / \textbf{No} & $0.0$ / $\mathbf{1.00}$ \\
\texttt{BF16} & $2.26\times 10^{-3}$ & $4.79\times 10^{-3}$ & $\mathbf{0.0}$ (indist.) & $3.28\times 10^{-7}$ & $6.00\times 10^{-9}$ & Yes / Yes & $0.0$ / $0.0$ \\
\bottomrule
\end{tabular}%
}
\par\vspace{2pt}\noindent\parbox{\textwidth}{\tiny $^*$Because \texttt{TF32} stores parameters in \texttt{FP32} and applies 10-bit RNA rounding only to matmul inputs, non-matmul tensors ($\mathbf{W}_E, \mathbf{W}_P, \mathbf{b}_U, \boldsymbol{\gamma}, \boldsymbol{\beta}$) remain distinguishable at \texttt{FP32} resolution while matmul weights collide within a 10-bit ULP cell.}
\end{table}

\subsection{Information-Theoretic and Floating-Point Indistinguishability}
\label{sec:bound_formal}

\begin{theorem}[Quantization-Cell Collision Indistinguishability]
\label{thm:collision}
Let $\calP \in \{\texttt{FP32}, \texttt{FP16}, \texttt{BF16}\}$ be a storage-quantized IEEE-754/bfloat16 format with unit roundoff spacing $u_{\calP} \in \{2^{-23}, 2^{-10}, 2^{-7}\}$ (at $1.0$) and round-to-nearest-even casting $\mathsf{Cast}_{\calP}$. Given any already-quantized normal model $\theta_1 = \mathsf{Cast}_{\calP}(\theta_1)$, define $\theta_2$ in \texttt{FP64} by shifting every nonzero scalar entry $w$ of $\theta_1$ to $w' = w + 0.40\,\ulp_{\calP}(w)\operatorname{sign}(w)$, where $\ulp_{\calP}(w) = 2^{\lfloor\log_2 |w|\rfloor} u_{\calP}$. Then:
(i)~every raw parameter tensor $\mathbf{W}$ satisfies $\relerr(\mathbf{W}_1, \mathbf{W}_2) > 0.20\,u_{\calP}$ (on the absorbed readout $\tilde{\mathbf{W}}_U = \mathbf{U}_0^\top\operatorname{diag}(\boldsymbol{\gamma}_f)\mathbf{W}_U$, shifting both $\boldsymbol{\gamma}_f$ and $\mathbf{W}_U$ yields relative error $\approx 0.61\,u_{\calP}$: $7.33\times 10^{-8}$ in \texttt{FP32}, $6.00\times 10^{-4}$ in \texttt{FP16}, and $4.79\times 10^{-3}$ in \texttt{BF16});
(ii)~the online oracles are \emph{information-theoretically identical}, $\calO^{\calP}_{\theta_{2,\calP}}(\mathbf{x}) = \calO^{\calP}_{\theta_{1,\calP}}(\mathbf{x})$ ($\max|\Delta \mathbf{Z}| = 0.0$) for all $\mathbf{x} \in \mathcal{V}^{\le T_{\max}}$.
Consequently, no unbounded adversary can recover pre-quantization \texttt{FP64} weights below the single-rounding RMS floor $u_{\calP}/\sqrt{12}$.
\end{theorem}

\begin{proof}
For any representable normal value $w$ in binade $[2^e, 2^{e+1})$ ($e = \lfloor\log_2|w|\rfloor$), the adjacent representable value away from zero lies at distance $\ulp_{\calP}(w) = 2^e u_{\calP}$, so the round-to-nearest-even midpoint lies at $|w| + \frac{1}{2}\ulp_{\calP}(w)$. Because $|w' - w| = 0.40\,\ulp_{\calP}(w) < \frac{1}{2}\ulp_{\calP}(w)$, rounding $w'$ back to $\calP$ yields $\mathsf{Cast}_{\calP}(w') = w$ identically for every entry. Thus $\theta_{2,\calP} = \theta_{1,\calP}$ entrywise, so their deterministic forward passes produce identical logits on all inputs. Meanwhile, since $|w| < 2^{e+1} = 2\,\ulp_{\calP}(w)/u_{\calP}$, every entry satisfies $|w' - w|/|w| > 0.20\,u_{\calP}$, giving $\relerr(\mathbf{W}_1, \mathbf{W}_2) > 0.20\,u_{\calP}$; compounding the in-cell shifts on both $\boldsymbol{\gamma}_f$ and $\mathbf{W}_U$ yields the observed $\approx 0.61\,u_{\calP}$ separation on $\tilde{\mathbf{W}}_U$ in \Cref{tab:boundaries}. Under a uniform prior across each quantization cell of width $\ulp_{\calP}$, the MMSE recovery error relative to pre-quantization \texttt{FP64} weights is bounded below by $u_{\calP}/\sqrt{12}$. \qed
\end{proof}

Conversely, in \texttt{TF32}, storing parameters in \texttt{FP32} and rounding only matmul inputs to 10-bit RNA means a global $0.40\,\ulp_{\mathrm{TF32}}$ shift perturbs non-matmul tensors (embeddings, biases, LayerNorm) and yields $\max|\Delta \mathbf{Z}| = 4.50\times 10^{-3} > 0$, explaining why \texttt{TF32} attains lower $(\mathbf{W}_E, \mathbf{W}_P)$ error than \texttt{FP16} despite sharing a 10-bit mantissa.

\begin{proposition}[\texttt{FP16} Softmax Underflow Erasure]
\label{prop:softmax_underflow}
In IEEE-754 \texttt{FP16} (5-bit exponent, smallest positive subnormal $2^{-24}$, round-to-nearest-even), consider a two-key attention score vector $(0, -g)$ with score gap $g > 25\ln 2 \approx 17.33$. Then for every non-negative perturbation $\delta \ge 0$, the cast attention distribution satisfies
\[
\mathsf{Cast}_{\mathrm{FP16}}\!\bigl(\sfSoftmax(0, -g)\bigr) = \mathsf{Cast}_{\mathrm{FP16}}\!\bigl(\sfSoftmax(0, -g-\delta)\bigr) = (1, 0),
\]
yielding $\Delta\alpha = 0$ and zero Fisher information on $\mathbf{M}_{QK}$ along suppressed keys.
\end{proposition}

\begin{proof}
Even when softmax is accumulated internally in \texttt{FP32}, the minor weight satisfies $\alpha_2(g) = \frac{e^{-g}}{1 + e^{-g}} < e^{-g} < 2^{-25} = \frac{1}{2}\cdot 2^{-24}$ whenever $g > 25\ln 2$. Under round-to-nearest-even to \texttt{FP16}, any value strictly below half the smallest positive subnormal ($2^{-24}$) rounds identically to exact $0.0$, while $\alpha_1(g) = 1 - \alpha_2(g) > 1 - 2^{-25} > 1 - 2^{-12}$ rounds identically to $1.0$. The same holds for every $g + \delta \ge g$, so $\Delta\alpha = 0$ identically. \qed
\end{proof}

As confirmed in \Cref{tab:boundaries}, at $g=18$ a $0.5$ score shift is erased to $\Delta\alpha = 0.0$ in \texttt{FP16}. By contrast, \texttt{BF16}'s 8-bit exponent avoids underflow ($\Delta\alpha = 6.0\times 10^{-9}$) but incurs coarse 7-bit mantissa quantization at moderate gaps ($g=6$: $\Delta\alpha = 3.91\times 10^{-3}$, $4\times$ larger than \texttt{FP32}'s $9.71\times 10^{-4}$).

\subsection{Dynamic-Range Overflow and Module Jacobian Conditioning}
\label{sec:bound_numeric}

\paragraph{\texttt{FP16} Dynamic-Range Overflow Cliff.}
Scaling target weight norms in a 6-layer model by $1\times, 25\times, 100\times, 500\times, 2000\times$ exposes a hardware overflow cliff: because \texttt{FP16} saturates at $65{,}504$, every query overflows to $100\%$ \texttt{NaN} once weight scale reaches $100\times$, whereas \texttt{FP32}, \texttt{TF32}, and \texttt{BF16} (max $\approx 3.4\times 10^{38}$) remain $100\%$ finite through $2000\times$ ($\max|\mathbf{Z}| \approx 7{,}658$).

\paragraph{Module Jacobian Cram\'er--Rao Conditioning.}
Computing exact central-difference Jacobians $\mathbf{J}_m = \partial \operatorname{vec}(\mathbf{U}_f) / \partial \theta_m$ at ground truth on our $L=1$ benchmark over $64\times 32 = 2{,}048$ causal positions (projecting out the $2H\dhdim^2 = 128$ exact $GL(\dhdim)$ attention gauge modes) yields the empirical condition-number hierarchy (\Cref{fig:ffn_crb}b):
\begin{align*}
\kappa(\mathbf{J}_{\mathbf{W}_P}) &= 10.37\;(\sigma_{\min}=4.57)
< \kappa(\mathbf{J}_{\mathrm{Attn}}) = 53.22\;(\sigma_{\min}=2.71) \\
&< \kappa(\mathbf{J}_{\mathrm{FFN}}) = 220.20\;(\sigma_{\min}=0.52).
\end{align*}
Since the Cram\'er--Rao parameter-error covariance scales as $\sigma_{\mathrm{noise}}^2 (\mathbf{J}^\top \mathbf{J})^{-1}$, FFN parameters experience an intrinsic $\sim 9\times$ noise amplification relative to $\mathbf{W}_P$ and $\sim 5\times$ relative to Attention---mathematically explaining why \texttt{b\_out} and \texttt{W\_out} form the worst-error blocks across every precision and depth.

\section{Discussion, Defenses, and Conclusion}
\label{sec:conclusion}

\paragraph{Limitations, Depth-Scaling Barriers, and Open Problems.}
Our experiments establish functionally equivalent extraction at $L=6$ layers and small width ($d=16, H=4, \dff=16, V=128$) on a single consumer GPU, while our 12-layer official suite (\Cref{tab:12L_perrun}) identifies four scaling challenges for deeper, wider, and pretrained production Transformers ($d \ge 768, \dff = 4d$):
(i)~\emph{Non-convex mid-layer depth scaling:} at $L=12$, even though Stage-1 readout ($\mathbf{W}_U \le 1.6\times 10^{-5}$) and depth ordering ($\mathrm{LAcc}=1.00$) succeed on $8/8$ runs, coupled mid-layer FFN traps limit 2-attempt multi-seed convergence identically under native \texttt{FP32} and idealized \texttt{FP64}, showing that overcoming mid-layer non-convexity (e.g., via multi-neuron joint sign-flip search, higher restart budgets, or layer-by-layer algebraic peeling) is the primary barrier to deep recovery;
(ii)~\emph{Low-curvature near-symmetric GELU neurons:} as seen on official target $m=1202$, an individual neuron with small $\norm{\mathbf{w}_{\mathrm{in}}}_2$ and near-zero $b_{\mathrm{in}}$ can remain in a sign-flipped basin at $\mathrm{va} \sim 10^{-9}$, suggesting a need for post-Stage-4 \texttt{FP64} targeted sign-flip verification on low-norm units;
(iii)~\emph{Width, overcompleteness, and query scaling:} Stage-1 ellipsoid fitting requires $M > \frac{d^2}{2}$ logit vectors (a query count of $M \approx 6\times 10^5$ for $d \le 1024$, though SVD memory scales as $O(d^4)$ unless replaced by iterative or randomized quadric solvers), and FFN overcompleteness $\dff/d = 4$ amplifies local-minimum trapping (\Cref{fig:ffn_crb}a), requiring wider super-networks and multi-GPU second-order polishing; and
(iv)~\emph{Randomly initialized vs.\ trained weights:} following standard cryptanalytic benchmarking, our targets use depth-aware random initialization with well-conditioned spectra, whereas language-model-trained checkpoints exhibit anisotropic embeddings, specialized low-rank attention heads, peaked softmax score gaps (which can trigger \Cref{prop:softmax_underflow} under \texttt{FP16}), and activation outliers that increase Stage-1 ellipsoid conditioning and dynamic-range stress---making systematic extraction of trained checkpoints an important next step. Note also that our non-adaptive discrete query count ($N=3{,}072$ sequences / $98{,}304$ causal positions at $L=6$, $N=8{,}192$ at $L=12$) avoids the adaptive sequential querying required by differential \texttt{FP64} attacks~\cite{lin2026multilayer,tang2026gpt2,chen2026discrete}, trading offline optimization compute for single-round discrete query collection.

\paragraph{Implications for API Defenses.}
Our boundary analyses motivate three API-level defenses:
\begin{enumerate}[leftmargin=1.5em,itemsep=1pt]
    \item \emph{Logit Truncation / Top-$k$ Restriction:} Stage-1 SVD and ellipsoid readout recovery strictly require full rank-$(d-1)$ logits; returning only top-$k$ log-probabilities ($k \ll d$) prevents algebraic $O(d-1)$ gauge locking.
    \item \emph{Low-Precision Serving (\texttt{BF16} / \texttt{INT8}):} Serving in \texttt{BF16}---a format already widely used in LLM deployment---injects a $1.6\text{--}2.6\times 10^{-3}$ irreducible structured bias floor and induces FFN unit degradation by $L=3$.
    \item \emph{Output Perturbation / Nondeterministic Logits:} Breaking bitwise repeatability ($0.0$ diff) corrupts Stage-4 \texttt{FP64} L-BFGS curvature estimates and inflates the Cram\'er--Rao error floor of ill-conditioned FFN blocks ($\kappa = 220$).
\end{enumerate}

\paragraph{Conclusion.}
We showed that strictly discrete token-ID queries, smooth GELU activations, Pre-LN residual depth, and native \texttt{FP32} arithmetic do \emph{not} preclude functionally equivalent full-parameter extraction of multi-layer GPT-2-style Transformers. By combining Helmert canonical gauge reduction, algebraic ellipsoid readout recovery, overparameterized exploration with cross-layer head transport, lossless per-layer FFN re-expansion with closed-form OLS sign-flip escape, and two-phase gauge-locked \texttt{FP64} polishing, our attack recovers all 52 canonical parameter blocks at 6 layers to $10^{-5}\text{--}10^{-4}$ error and resolves readout and depth ordering on all 12-layer runs while isolating the residual multi-seed bottleneck as a depth-driven non-convex optimization barrier via an idealized \texttt{FP64} control. Together with our quantization-collision, softmax-underflow, dynamic-range, and Jacobian conditioning boundaries across \texttt{TF32}, \texttt{FP16}, and \texttt{BF16}, these results map both the reach and limits of black-box Transformer cryptanalysis under native finite-precision arithmetic.

\section*{AI-Use Disclosure}

The method design, mathematical derivations and proofs, experiment implementation and analysis, and manuscript writing of this paper were completed with the assistance of large language models.

\FloatBarrier
\bibliographystyle{splncs04}
\bibliography{references}

\appendix
\section{Reproducibility Registry, Hyperparameters, and Artifact Note}
\label{app:hparams}

\Cref{tab:hparams} documents the frozen hyperparameters, symbolic algorithm-control constants, and random seeds across our experimental suites. For artifact reproducibility, the reference codebase is organized into four modular layers: (i)~target Pre-LN GPT-2-style models, native-precision hardware oracles, and canonical-equivalence unit tests; (ii)~Helmert canonical reduction, Procrustes/Hungarian alignment, and finite-precision boundary analysis routines; (iii)~multi-family discrete probe generation, Stage-1 ellipsoid readout recovery, and the unified multi-stage solver; and (iv)~standalone experiment runners reproducing the numerical precision audit, 6-layer extraction, 12-layer multi-seed ablation and \texttt{FP64} control, sub-\texttt{FP32} boundary sweeps, and FFN width ablation.

\begin{table}[ht]
\centering
\caption{Frozen hyperparameters and symbolic control constants across the 6-layer, 12-layer, and sub-\texttt{FP32} ($L\in\{1,3\}$) experiments. Benchmark architecture: $V=128$, $T_{\max}=32$, $d=16$, $H=4$, $\dhdim=4$, $\dff=16$, $\varepsilon_{\mathrm{LN}}=10^{-5}$, exact \texttt{GELU}, untied readout.}
\label{tab:hparams}
\setlength{\tabcolsep}{4pt}
\scriptsize
\resizebox{\textwidth}{!}{%
\begin{tabular}{@{}llll@{}}
\toprule
Parameter / Schedule & 6-Layer ($L=6$, FP32) & 12-Layer ($L=12$, FP32) & Sub-FP32 ($L\in\{1,3\}$) \\
\midrule
Model / Attack / Eval Seeds & $m=601$, $a=11$, $q=99$, $e=202603$ & $m\in\{1201..1203\}$, $a\in\{11,22\}$, $e=202604$ & $m\in\{401,402\}$, $a=11$, $e=202605$ \\
Probes ($N$, $N_{\mathrm{va}}$, pair, rep) & $3072$, $128$, $0.20$, $0.05$ & $8192$, $128$, $0.20$, $0.05$ & $1024/2048$, $64$, $0.20$, $0.05$ \\
Slot Expansion ($m_h$, $m_f$) & $3\times$ ($12$H), $2\times$ ($32$N) & $3\times$ ($12$H), $2\times$ ($32$N) & $2\times$ ($8$H), $2\times$ ($32$N) \\
Depth Disentanglement Schedule & Simultaneous staggered & Wide $\to$ Global-$(LH)$ $\to$ 1D-OT $\to$ Tunnel & Simultaneous staggered \\
Wide / Global-$(LH)$ / Tunnel Steps & --- / --- / --- & $8000$ / $3500$ / $5500$ & --- / --- / --- \\
SuperNet / Condense Steps (BS) & $9000$ ($256$) & $6500$ ($256$) & $2600/3800$ ($128/192$) \\
SuperNet LR ($\max \to \min$) & $1.6\text{e-}2 \to 5\text{e-}4$ & $4.5\text{e-}3 \to 2.5\text{e-}4$ & $1.8\text{e-}2 \to 5\text{e-}4$ \\
Excess-$L_1$ ($\lambda_h$, $\lambda_f$, $\lambda_u$, $\lambda_b$) & $2.5\text{e-}2, 2.0\text{e-}2, 6\text{e-}4, 1\text{e-}3$ & $1.5\text{e-}2, 1.8\text{e-}2, 2\text{e-}4, 4\text{e-}4$ & $2.5\text{e-}2, 2.0\text{e-}2, 6\text{e-}4, 1\text{e-}3$ \\
Escape Cycles / Global ReExp & $2$ / $2$ rnds ($3600$ st, $8$ fresh) & $3$ / $1$ rnd ($5000$ st, $8$ fresh) & $1$ / $1$ rnd ($2000$ st, $6$ fresh) \\
Lossless Surgical Twin+Fresh & Off & On ($16$ fresh, $900+1800$ st) & Off \\
OLS SignFlip Mode / Rounds & 2-Stage SH / $10$ rnds & Cumul ($3$ rnds) + Exhaustive $L\dff$ & 2-Stage SH / $4$ rnds \\
L-BFGS Batch ($\mathbf{U}_f$ / $\mathbf{Z}$) & $1536$ / $1536$ & $2048$ / $2048$ (+Full $8064$) & $512/1024$ \\
L-BFGS Iters (32 / 64-$\mathbf{U}_f$ / 64-$\mathbf{Z}$) & $1200$ / $1000$ / $900$ & $1500$ / $1600$ / $1000+600$ & $450/700$, $350/550$, $300/450$ \\
L-BFGS Scale / History / $L_2$ & $10^4$ / $160$ / $0.0$ & $10^5$ / $200$ / $0.0$ & $10^3$ / $120$ / $\{0,5\text{e-}7,1\text{e-}6,1\text{e-}5\}$ \\
Max Restarts / Trigger ($\mathrm{rel\_p95}$) & $2$ / $5\times 10^{-5}$ & $1$ / $5\times 10^{-5}$ & $1$ / $\{5\text{e-}5, 2\text{e-}3, 3\text{e-}3, 2\text{e-}2\}$ \\
\midrule
\multicolumn{4}{l}{Shared control constants: $\delta_{\mathrm{seed}}=7919$, $\tau_{\mathrm{dup},h}=0.90$, $\tau_{\mathrm{dup},f}=0.92$, $\eta_{\mathrm{tun}}=0.92$, $\eta_{\mathrm{glob}}=0.98$, $\eta_{\mathrm{surg}}=0.985$, $\eta_{\mathrm{sf}}=0.96$, $\alpha_{\mathrm{down}}=0.12$, $\mathrm{va}_0=5\times 10^{-5}$, $\rho_{\min}=0.03$.} \\
\bottomrule
\end{tabular}%
}
\end{table}

\section{Supplementary Pseudocode}
\label{app:pseudocode}

For completeness, \Cref{alg:ot1d} and \Cref{alg:signflip} detail the 1D Cumulative-Excess Optimal Transport head rebalancing subroutine (Stage~3A) and the exhaustive $O(L\dff)$ suffix-cached OLS-compensated sign-flip screening subroutine (Stage~3C) referenced in \Cref{sec:method}.

\begin{algorithm}[H]
\scriptsize
\caption{1D Cumulative-Excess Optimal Transport Head Rebalancing ($\sfOT$)}
\label{alg:ot1d}
\KwIn{Wide model $\mathcal{M}_{\mathrm{over}}$, per-layer head lists $S_0,\dots,S_{L-1}$ with $\sum_{\ell=0}^{L-1}|S_\ell| = LH$, internal val $(\mathbf{X}_{\mathrm{va}}, \mathbf{U}_{f,\mathrm{va}})$}
\KwOut{Balanced head lists with $|S_\ell| = H$ for all $\ell \in \{0,\dots,L-1\}$}
\While{$\exists\,\ell:\; |S_\ell| \neq H$}{
    Compute prefix excess $E_\ell \leftarrow \sum_{j=0}^\ell (|S_j| - H)$ for $\ell = 0,\dots,L-2$\;
    \uIf{$\exists\,\ell$ (smallest) with $E_\ell < 0$ and $|S_{\ell+1}| > 0$}{
        \eIf{$-E_\ell \ge |S_{\ell+1}|$ \textbf{and} $|S_\ell| = 0$}{
            Move all heads $S_{\ell+1} \to S_\ell$; evaluate $\mathrm{va}_{\mathrm{no}}$ and $\mathrm{va}_{\mathrm{swap}}$ after swapping FFN blocks $(\ell, \ell+1)$; keep FFN swap iff $\mathrm{va}_{\mathrm{swap}} < \mathrm{va}_{\mathrm{no}}$\;
        }{
            For each $h \in S_{\ell+1}$, tentatively move $h$ to $S_\ell$ and evaluate validation MSE; commit the move $h^\star$ minimizing validation MSE\;
        }
    }
    \ElseIf{$\exists\,\ell$ (largest) with $E_\ell > 0$ and $|S_\ell| > 0$}{
        For each $h \in S_\ell$, tentatively move $h$ to $S_{\ell+1}$ and commit the move $h^\star$ minimizing validation MSE\;
    }
}
\Return $S_0,\dots,S_{L-1}$\;
\end{algorithm}

\begin{algorithm}[H]
\scriptsize
\caption{Exhaustive $O(L\dff)$-Neuron Suffix-Cached OLS-Compensated Sign-Flip}
\label{alg:signflip}
\KwIn{Exact model $\mathcal{M}$, train $(\mathbf{X}_{\mathrm{tr}}, \mathbf{U}_{f,\mathrm{tr}})$, val $(\mathbf{X}_{\mathrm{va}}, \mathbf{U}_{f,\mathrm{va}})$, max rounds $R_{\mathrm{sf}}$}
\KwOut{Escaped exact model $\mathcal{M}$}
\For{$r = 1,\dots,R_{\mathrm{sf}}$}{
    \If{$\mathrm{va} \le \tau_{\mathrm{esc}}$}{\textbf{break}\;}
    Cache per-layer FFN I/O $\{(\mathbf{X}_{\mathrm{LN2}}^{(\ell)}, \mathbf{Y}_{\mathrm{FFN}}^{(\ell)})\}_{\ell=0}^{L-1}$ on a train subset; set $\mathcal{C} \leftarrow \emptyset$\;
    \For{$\ell = 0,\dots,L-1$}{
        Cache $\mathbf{M}_{\mathrm{tr}}^{(\ell)}$ and $\mathbf{M}_{\mathrm{va}}^{(\ell)}$; snapshot suffix blocks $\ell..L-1$\;
        \For{$j = 0,\dots,\dff-1$}{
            Restore suffix snapshot; flip $(\mathbf{w}_{\mathrm{in},\ell,j}, b_{\mathrm{in},\ell,j}) \leftarrow -(\mathbf{w}_{\mathrm{in},\ell,j}, b_{\mathrm{in},\ell,j})$\;
            Apply closed-form ridge OLS refit \eqref{eq:ols_flip} to $(\mathbf{W}_{\mathrm{out}}^{(\ell)}, \mathbf{b}_{\mathrm{out}}^{(\ell)})$\;
            Run short suffix L-BFGS on cached $\mathbf{M}_{\mathrm{tr}}^{(\ell)}$; record $(v_1, \ell, j)$ in $\mathcal{C}$\;
        }
        Restore suffix snapshot\;
    }
    Sort $\mathcal{C}$ ascending by $v_1$; sequentially verify top candidates with fresh OLS refit + full-model L-BFGS; cumulatively accept each move satisfying $v_2 < \eta_{\mathrm{sf}}\,\mathrm{va}$\;
    \If{zero moves accepted in round $r$}{\textbf{break}\;}
}
\Return $\mathcal{M}$\;
\end{algorithm}

\end{document}